\documentclass{aa}

\newcommand{\teff}{$T_{\rm eff}$\,}
\newcommand{\logg}{$\log g$\,}

\newcommand{\feh}{[Fe/H]}

\newcommand{\vsini}{$v\sin i$\,}
\newcommand{\kms}{km\,s$^{-1}$\,}
\newcommand{\logrhk}{$\rm log\,R^{\prime}_\mathrm{HK}$\,}
\usepackage{ulem,xcolor,tikz}

\usepackage{placeins}
\usepackage{float}   

\usepackage{graphicx}
\usepackage{hyperref}
\usepackage{txfonts} 
\usepackage[flushleft]{threeparttable}
\usepackage{lscape}   
\usepackage{natbib}
\usepackage{booktabs}

\usepackage[switch]{lineno}

\usepackage{orcidlink}

\usepackage{multirow, makecell}
\definecolor{antiquewhite}{rgb}{0.98, 0.92, 0.84}
\definecolor{magnolia}{rgb}{0.97, 0.96, 1.0}

\bibpunct{(}{)}{;}{a}{}{,} 
\makeatother

\begin{document}

   \title{The GAPS Programme at TNG \thanks{Based on observations made with the Italian Telescopio Nazionale {\it Galileo} (TNG), operated on the island of La Palma by the INAF - {\it Fundaci\'on Galileo Galilei} at the {\it Roque de los Muchachos} Observatory of the {\it Instituto de Astrof\'isica de Canarias} (IAC) in the framework of the Large Programme Global Architecture of Planetary Systems (GAPS; PI: Micela, ID: A37TAC\_31) and the Large Programme Building a Road to the In-Depth investiGation of Exoplanetary atmosphereS (BRIDGES) (PI: Borsa, ID: A48TAC$\_$52)}}

   \subtitle{LXXXIV. Determining stellar abundance ratios as diagnostics of exoplanet characterisation}

   \author{M. Baratella\inst{1}\corrauth{martina.baratella@eso.org}
          \and
          K. Biazzo\inst{2}
          \and
          D. Polychroni\inst{3,4}
          \and
          D. Turrini\inst{3,4}
          \and
          A.~S.~Bonomo\inst{3}
          \and S. Desidera\inst{8}
          \and  
          D. Sicilia\inst{5}
          \and F. Manni\inst{3,6}
          \and
          F. Borsa\inst{7}
          \and 
          V. Nascimbeni\inst{8}
          \and
          E. Pacetti\inst{9}
          \and
          E. Schisano\inst{9}
          \and
          P. Simonetti \inst{10,4}
          \and S. L. Ivanovski \inst{10}
          \and G. Scandariato\inst{6}
          \and F. Amadori\inst{3}
          \and G. Piccinini\inst{11,13}
          \and A. Bignamini\inst{10}
          \and S. Colombo\inst{11}
          \and A. Ghedina\inst{12}
          \and R. Cosentino\inst{12}       
          }

   \institute{European Southern Observatory, Alonso de Córdova 3107, Vitacura, Región Metropolitana de Santiago, Chile 
         \and  INAF -- Osservatorio Astronomico di Roma, Via Frascati 33, I-00078 Monte Porzio Catone (Roma), Italy 
         \and INAF -- Osservatorio Astrofisico di Torino, Via Osservatorio 20, Pino Torinese (To), Italy  
         \and ICSC -- Italian Research Centre on High Performance Computing, Big Data and Quantum Computing, Via Magnanelli 2, Casalecchio di Reno, 40033, Italy 
         \and INAF -- Osservatorio Astrofisico di Catania, Via S. Sofia 78, 95123 Catania, Italy 
         \and Department of Physics, University of Rome Tor Vergata, Via della Ricerca Scientifica 1, 00133 Rome, Italy 
         \and INAF -- Osservatorio Astronomico di Brera, Via E. Bianchi 46, 23807, Merate (LC), Italy 
         \and INAF -- Osservatorio Astronomico di Padova, Vicolo dell’Osservatorio 5, 35122 Padova, Italy 
         \and INAF -- Istituto di Astrofisica e Planetologia Spaziali, Via Fosso del Cavaliere 100, 00133, Roma, Italy 
         \and INAF -- Osservatorio Astronomico di Trieste, Via Giambattista Tiepolo, 11, I-34131, Trieste (TS), Italy 
         \and INAF -- Osservatorio Astronomico di Palermo, Piazza del Parlamento 1, I-90134, Palermo, Italy
         \and Fundación Galileo Galilei – INAF, Rambla José Ana Fernandez Pérez 7, 38712 Breña Baja, TF, Spain 
         \and Università degli Studi di Palermo, Dipartimento di Fisica e Chimica, via Archirafi 36, Palermo, Italy
             \\
            }

   \date{Received xxx; accepted xxx}

  \abstract
   {Exoplanet characterisation relies largely on an accurate and precise stellar analysis.}
   {We present the detailed chemical characterisation of 17 targets observed within the Global Architecture of Planetary Systems (GAPS) programme for planet atmosphere studies and investigate what the stellar abundance ratios reveal about planet formation and composition. }
   {We analysed HARPS-N spectra to derive the stellar atmospheric parameters and abundances of C, N, O, Mg, Si, S, Ti, Fe, and Ni, with O also derived from the 7770\,\AA\ triplet in archival CARMENES spectra. We combined these stars with previous GAPS analyses into a homogeneous sample of 55 stars and used three representative stars as boundary conditions for population synthesis simulations.}
   {The C/O ratios of all stars with measured C and O are below 0.8, indicating silicate-dominated solids in their discs, and 63$\%$ of the stars have Mg/Si $>1$, which indicates an olivine- and pyroxene-dominated mineralogy. [O/Fe], O/Si, and O/S decrease and C/O increases with total planetary mass, but these trends appear to weaken or vanish when the common dependence on [Fe/H] is controlled for, and they do not appear to be significant without the young-star subsample. The comparison of stellar and planetary C/O, N/O, and C/N for nine star-planet pairs gives qualitative indications of where and how the planetary envelopes were accreted, but the uncertainties and the stellar N, which we assumed to scale with O for some systems, prevent firm conclusions. The simulations show that the stellar composition, together with the stellar and disc masses, sets the disc solids reservoir: richer reservoirs form giant planets more efficiently, with more super-Jovians and brown dwarfs, and poorer reservoirs mainly form sub-Jovians.}
   {Metallicity emerges as one of the dominant factors in the observed abundance-planet mass trends, while the stellar composition in the simulations acts together with the stellar and disc masses. The large star-to-star spread in abundance ratios shows that solar-scaled compositions are inadequate for modelling individual systems.}


   \maketitle
   \nolinenumbers

\section{Introduction} \label{intro}

The number of exoplanets discovered to date has exceeded 6400\footnote{\url{https://exoplanetarchive.ipac.caltech.edu}}. They were mainly found through transits or radial velocity (RV) detections. These two complementary techniques (when applied to the same planetary system) allow us to obtain information on orbits, masses, radii, and finally, mean densities. At the same time, follow-up spectroscopic observations (from the ground or from space) have opened the study of the chemical composition of planetary atmospheres. 

By complementing these direct probes, the spectroscopic characterisation of the host star offers an indirect but powerful window into the planet itself. Because star and planet are thought to have formed from the same material, the stellar chemical composition traces that of the planet-forming environment. This connection is now exploited to investigate multiple stages of exoplanet science, from formation history to occurrence statistics \citep[e.g.][]{2022tautvaisiene,2022A&A...663A.161M,2023strassmeier}. At the level of individual elements, $\alpha$-elements inform planet formation theories \citep{2006robinson}, with \cite{2026ghezzi} suggesting that $\alpha$-elements enrichment might facilitate the formation of large planets in metal-poor environments. \cite{2021spina} also demonstrated that anomalous stellar composition (e.g. chemical differences between the two companions in a binary system) can reveal past planet engulfment episodes. However, as pointed out by \cite{2024teske}, these differences can have other reasons, such as atomic diffusion and differences in the evolutionary state \citep{2015biazzo}. More broadly, stellar metallicity alone can be used to predict the exoplanet occurrence rates, for instance in the presence of giant planets around stars with an iron abundance above +0.2-0.3\,dex on average \citep{2019adibekyan}. In addition, \cite{2018petigura} showed that the occurrence of warm super-Earth (with R = 1.0-1.7 R$_{\oplus}$) planets is constant with the metallicity of the host stars, while the occurrence of warm sub-Neptune (with R=1.7-4.0 R$_{\oplus}$) planets doubles with the metallicity.  

This stellar proxy is most powerful in formation history because planet formation models rely heavily on the composition of the protoplanetary disc, which can, to first approximation, be linked to the host star composition. For example, we can obtain insights into the time and place of formation of giant planets in the disc by comparing the stellar and planetary compositions, specifically, the normalised abundance ratios (X/Y$^*$ = $\frac{X/Y_{\mathrm{P}}}{X/Y_{\star}}$) such as C/O$^*$, C/N$^*$, N/O$^*$, and S/N$^*$ \citep[][]{2021ApJturrini, 2022pacetti}. Another example is the indirect study of the bulk composition of terrestrial planets via the Mg/Si and Fe/Si stellar ratios \citep{2018hinkel}. Finally, by measuring volatile and refractory elements, we can break the degeneracies introduced by studying C/O alone \citep{2023chachan}.

It is evident that detailed and accurate stellar characterisation is pivotal to accurately characterise exoplanets. 
For this reason, efforts are ongoing to deliver homogeneously derived sets of stellar parameters and elemental abundances \citep[e.g.][]{2022tautvaisiene,2022A&A...663A.161M,2023strassmeier}. In this sense, high-resolution ($R > 40\,000$ on average) spectroscopy is the best tool for deriving precise stellar atmospheric parameters, specifically, the effective temperature (\teff), surface gravity (\logg), and metallicity. We used the iron (Fe) abundance, specifically, the ratio [Fe/H]\footnote{[X/H] = $\log_{10}(N_X/N_H)_\star - \log_{10}(N_X/N_H)_\odot$, where X denotes the element of interest, H denotes hydrogen, and $N_X$ and $N_H$ are the absolute numbers of atoms of the corresponding elements in the stellar and solar reference, respectively.}, as a proxy of the metallicity of the star because the spectra of our targets are particularly rich in Fe transitions. With these values as priors, we can then derive the precise stellar mass and radius using stellar energy distributions or evolutionary tracks. 

Given the tight interplay between stellar parameters and inferred abundances, homogeneity is crucial. Within the Global Architecture of Planetary Systems (GAPS) programme at Telescopio Nazionale \textit{Galileo} (TNG; \citealt{2013covino}), targets are analysed spectroscopically in a uniform way, following well-defined strategies that depend mainly on their age. On one hand, young and relatively young targets (ages younger than $\sim$ 500 Myr) are characterised with the approach described in \cite{2020baratella_gaps} and \cite{2024filomeno}. This was developed to overcome issues related to stellar activity, which is more intense at these ages \citep[see][for more details]{2020baratella_ges} and affects the values of micro-turbulence velocity parameter $V_t$ (and consequently, the abundances). On the other hand, older targets are analysed using the methods described in \cite{2022biazzo}, namely standard spectroscopic techniques. Despite the two different approaches, the tools, line lists, and model atmospheres used are the same in both strategies. 

A stellar sample characterised with this level of internal homogeneity is directly suited to population-level studies, where individual stellar peculiarities can be meaningfully compared and are not obscured by methodological offsets between targets. While population synthesis models have historically assumed a solar chemical composition for the protoplanetary disc \citep[e.g.][]{2021ApJturrini}, we took a star-specific approach: we used the individually measured chemical compositions of planet-hosting stars as boundary conditions for a dynamical formation and migration code (the Planetary GROwth and MIgration Track, GroMiT, \citealt{polychroni2023}) that links the observed stellar abundance patterns explicitly to predicted planetary populations.

We present a detailed characterisation of planet-host stars observed within the GAPS consortium to study the atmospheres of a selected sample of hot Jupiters in the visible (VIS) and near-infrared (NIR). In particular, the spectra of stars were obtained from the Building a Road to the In-Depth investiGation of Exoplanetary atmosphereS (BRIDGES; P.I. Borsa, \citealt{2025sicilia}) programme, which is complementing the GAPS observations with the aim to understand the structure, origin, and evolution of planetary atmospheres. We therefore derived stellar \teff, \logg, $V_t$, and [Fe/H] for a set of 17 targets, selected based on their projected rotational velocity and spectral type, as described in Sect. \ref{sample}. With these, we derived abundances of key diagnostic elements, specifically, carbon (C), nitrogen (N), oxygen (O), magnesium (Mg), silicon (Si), sulfur (S), titanium (Ti), and nickel (Ni). The analysis and the results are described extensively in Sects. \ref{an} and \ref{res}, while in Sect. \ref{discussion} we discuss the implications for planet formation models, including population synthesis application. Finally, we draw our conclusions in Sect. \ref{conclusion}.

\setlength{\tabcolsep}{6.5pt}
\begin{table*}[ht!]
\caption{Stellar parameters, activity indexes, and rotational velocities.}
\label{tab:parameters}
\small
\begin{tabular}{lccccccccccccccr}
\toprule
Name & \teff & $\sigma_{T_{\mathrm{eff}}}$ & $\log g$ & $\sigma_{\log  g}$ & V$_t$ & $\sigma_{V_t}$ & [Fe/H] & $\sigma_{\mathrm{[Fe/H]}}$ & \logrhk & $\sigma_{ \log{R^{\prime}_\mathrm{HK}}}$  & \vsini & $\sigma_{v \sin i}$ \\
 & (K) & (K) &  &  & (\kms) & (\kms) &  & & &&(\kms)&(\kms)\\ \hline
\midrule
HAT-P-1  &5964    &    42 & 4.26  &   0.08 & 1.12   & 0.09  & 0.13  &  0.03 & $-5.1419$ & 0.0019 & 3.5 & 0.5 \\
HAT-P-11$^{(a)}$ & 4768 &100 & 4.50 & 0.10& 0.67 & 0.15 & 0.18 & 0.13 &$-4.7546$ & 0.0004 & 2.1 & 0.5\\
HAT-P-33$^{(a)}$ & 6660 & 50 & 4.09 & 0.10 & 1.78 & 0.15 & 0.04 & 0.07 & $-4.9355$ & 0.0045 & 17.5 & 0.6\\
HAT-P-47 & 6790  &     124 & 4.23  &   0.13  &1.71&    0.15 & 0.07 &   0.06  & $-4.8255$ & 0.0036 &12.5 & 0.6  \\
HAT-P-67$^{(a)}$ & 6424 & 75 & 4.07 & 0.10 & 1.68 & 0.02 & 0.06 & 0.11 & $-4.6622$ & 0.0010 & 14.4 & 0.6\\
HD\,80606 & 5593  &      40 & 4.44  &   0.10 &  1.06  &  0.15 & 0.37&   0.04 & $-5.0936$ & 0.0038 & 2.4 & 0.5\\
HD\,189733 & 5087   &     73  & 4.60  &   0.10  &1.02 &   0.21  & $-0.004$   & 0.038  & $-4.4894$ & 0.0001 & 3.1 & 0.5 \\
HD\,209458 & 6086    &    59 & 4.35   &  0.11 & 1.14  &  0.13  &0.03   &0.04 & $-4.9770$ & 0.0002 & 3.8 & 0.5\\
HD\,332231  &6146   &     44 & 4.28 &    0.08  &1.29 &   0.09&  0.04  &  0.03  & $-4.9890$ & 0.0018 & 5.1 & 0.5\\
KELT-3 & 6434 & 64 & 4.12 & 0.09 & 1.5 & 0.09 & 0.10 & 0.04 & $-4.8909$ & 0.0038 & 8.8 & 0.5\\
KELT-4 & 6425      &  68 & 4.11   &  0.09  &1.56  &  0.10 & $-0.09$  &  0.04 & $-5.0079$ & 0.0017 & 5.9 & 0.5\\
KELT-8  &5742    &    44  &4.19   &  0.08  &1.06  &  0.10 & 0.26   & 0.04 & $-5.0341$ & 0.0047 & 2.8 & 0.5 \\
WASP-12&  6267    &    71&  4.10  &   0.10 & 1.34  &  0.08 & 0.19   & 0.04  & $-5.1772$ &0.0432 & 3.3 & 0.5\\
WASP-127&  5797   &     35 & 4.08   &  0.06  &1.07  &  0.06 & $-0.21$  &  0.03 & $-5.0023$ & 0.0041 & 2.1 & 0.5\\
WASP-35 & 5951    &    37 & 4.18   &  0.07  &1.15  &  0.09 & $-0.13$  &  0.02 & $-4.9736$ &  0.0061 & 3.1 & 0.5\\
WASP-69$^{(a)}$ & 4850 & 50 & 4.52 & 0.07 & 0.65 & 0.20 & 0.27 & 0.09 & $-4.5832$ & 0.0005 & 2.6 & 0.5\\
WASP-76  &6367  &      53  &4.25   &  0.09 & 1.51  &  0.07 & 0.36 &   0.03  & $-5.1055$ & 0.0008 & 3.6 & 0.5\\

\bottomrule
\end{tabular}
\begin{tablenotes}
    \small {
 \item{Notes: Columns 2 to 8 list the stellar parameters from the spectroscopic analysis. Columns 9 and 10 list the activity indexes, and Cols. 11 and 12 list the rotational velocities and relative uncertainties. $\sigma_{\mathrm{[Fe/H]}}$ is the quadratic sum of the line-by-line scatter (EWs) and the contribution from the parameter uncertainties. $^{(a)}$: Stellar parameters were computed with the manual procedure using \textit{pymoogi}}}. The activity indexes were computed for each star using the B-V colour and the systemic velocity taken from SIMBAD whenever available (for the few cases where SIMBAD does not report these parameters, we retrieved them from the NASA Exoplanet Archive).
\end{tablenotes}
\end{table*}

\section{Stellar sample and data}\label{sample}

We selected stars with spectral types between F5 and K5. This corresponds to effective temperatures of roughly 6800 and 4000\,K. We included only stars with projected rotational velocities (\vsini) below 20\,\kms. We derived the \vsini\,values and their uncertainties from the calibration between the full width at half maximum (FWHM) of the cross-correlation function (CCF) and \vsini\,developed by \cite{Raineretal2023}. The results are listed in Table\,\ref{tab:parameters}. This selection minimises potential issues related to line blending or molecular features stronger in very cool stars. It also avoids the strong line broadening associated with rapid rotation. These stars have never been characterised before within the GAPS programme.

In total, we selected 17 stars with available spectra obtained with the HARPS-N in the VIS and GIANO-B spectrographs in the NIR (in GIARPS configuration, \citealt{2017claudi}) at the TNG telescope. The resolution for the VIS spectra is $R \sim 115\,000$ and spectral wavelength coverage spans $\lambda \sim 3900 - 6900$\,\AA\, \citep{2012cosentino}. Instead, the NIR spectra have $R \sim 50\,000$ and span from 0.95 to 2.45 $\mu\text{m}$. The spectra were reduced using the standard Data Reduction Software (DRS) pipeline \citep{Pepeetal2002}, which follows the usual steps for spectral reduction, including the computation of RVs with appropriate cross-correlation masks. The spectra from multiple observations, in-transit and out-of-transit, were co-added in order to maximise the signal-to-noise ratio ($S/N$) 
\footnote{The Rossiter-McLaughlin (RM) effect of a transiting hot Jupiter distorts the line profiles by $\sim$1\%, while its impact on equivalent widths is even smaller. For HAT-P-33, the star with the largest RM amplitude in our sample, the ARES equivalent widths measured on co-added spectra including and excluding in-transit exposures differ by $\lesssim2-3\%$, corresponding to $\lesssim$0.01\,dex, with no systematic dependence on excitation potential or ionisation stage. Comparable differences are found between co-added spectra differing only in $S/N$, indicating that the impact of the RM effect is below this level and negligible for the determination of our stellar parameters and elemental abundances.}.

We also searched for NIR archival spectra to derive the O abundance from the triplet lines at 7771.94, 7774.16, 7775.39\,\AA. These wavelengths are not covered by HARPS-N (or GIANO-B spectra). 
We found CARMENES spectra for all stars except HAT-P-33, HAT-P-47, HD\,80606, KELT-3, and KELT-4.

\section{Method and analysis} \label{an}

In this section, we present the details of our spectroscopic analysis to derive stellar parameters and abundances using two main techniques: equivalent width (EW) and spectral synthesis. The choice of using both techniques depends on the specific atomic lines or molecular bands used, as described below. 

\subsection{Stellar parameters and iron} \label{q2}

In order to assess the level of the stellar activity of the stars, we computed the activity indexes \logrhk \,as the weighted mean of the individual values obtained from the single-epoch HARPS-N observations (Table\,\ref{tab:parameters}). We used the YABI platform \citep{Hunter2012} hosted at the Italian Center for Astronomical Archives (IA2) data centre\footnote{\url{https://www.ia2.inaf.it}}. The activity indices span from $-4.58$ to $-5.18$, indicating overall that our stars are older than around 500\,Myr - 1\,Gyr \citep{2025carvalho}. Given the relatively low level of stellar activity and the accordingly old age of our sample, we followed the same procedure as in \cite{2022biazzo}. In particular, we used the same line list (which is presented in Sect.\,\ref{tab:linelist}), model atmospheres, and tools.

We used the software Automatic Routine for line Equivalent width in stellar Spectra (ARES, v2 \citealt{2015sousa}) to measure the EWs of neutral and ionised Fe (and elements listed in Sect. \ref{EW}) lines by fitting a Gaussian profile. For each target, from the final list, we excluded lines with uncertainties larger than 10$\%$ and manually checked with IRAF the EWs larger than 150\,m\AA\,(for which Gaussian fitting has limitations). We carefully examined lines in the bluer part of the spectra, as heavy crowding in these metal-rich stars prevents ARES from performing a good internal continuum placement.

For the stellar parameters \teff, \logg,\ and $\mathrm{V}_t$, we used the qoyllur-quipu $q^2$ tool \footnote{\url{https://github.com/astroChasqui/q2}} \citep{Ramirez2014}. The tool automatically iterates MOOG (2019 version, \citealt{2012sneden}) to derive stellar parameters using the EW method in the local thermodynamic equilibrium (LTE) approximation. In particular, \teff is derived by imposing the excitation equilibrium of \ion{Fe}{I} lines (i.e. no trend between A(Fe) and excitation potential energy, E.P.); \logg is obtained when the ionisation equilibrium is satisfied between \ion{Fe}{I} and \ion{Fe}{II}; $\mathrm{V}_t$ instead is derived when weak and strong \ion{Fe}{I} lines have the same abundance.

However, for some stars we derived the parameters manually using the Python version of MOOG, \textit{pymoogi}\footnote{\url{https://github.com/madamow/pymoogi}} \citep{2017adamow}. This is because $q^2$ was developed mainly to analyse solar twins (i.e. stars with \teff\ $\sim \pm100$\,K, with \logg\ $\sim \pm 0.1$ dex, and \feh $\sim \pm 0.1$ from the solar values). If the star is too cool or if there are not sufficient Fe lines because of its rotation, the code will not converge to the final stellar parameters. For the uncertainties with $q^2$ and the manual procedure, we followed the same criteria as \cite{Ramirez2014} and \cite{2022biazzo}, respectively, for consistency. In particular, for the manual procedure, the uncertainties on the stellar parameters were computed by varying each individual parameter (while keeping the others fixed) until the excitation, ionisation, and weak-to-strong lines equilibria are not consistent with zero: for example, in case of the excitation equilibrium, the \teff is changed until the slope between the A(Fe) and E.P. is larger than its error; for the error on gravity we changed \logg until the difference \ion{Fe}{I}-\ion{Fe}{II} becomes larger than the quadratic sum of the errors; for V$_t$ we applied the same criteria as \teff to the trend between individual Fe lines and their reduced EW. For a detailed explanation, we refer to our previous works \citep{2020baratella_ges,2022biazzo}. 

In general, our stars are all dwarfs; therefore, we used the ATLAS9 Kurucz model atmospheres, linearly interpolated from the \cite{2003castelli} grid. The input parameters were estimated as described in \cite{2025nardiello}: the \teff was derived using the tool \textit{colte}\footnote{\url{https://github.com/casaluca/colte}} \citep{2021casagrande} with the \textit{Gaia} \citep{2023gaia} and 2MASS \citep{2003cutri} photometry; the \logg was estimated from the classical equation using \textit{Gaia} parallaxes \citep[see][for the details]{2020baratella_ges}; finally, V$_t$ was derived using the relations in \cite{2016dutra}. Specifically for \teff, we also included the reddening E(B-V) for all stars from \cite{2021paegert}; it is, however, negligible for stars closer than 100 pc to the Sun.
The results and uncertainties of stellar parameters and mean [Fe/H] abundances of each individual target in our sample are reported in Table\,\ref{tab:parameters}. The individual values of \ion{Fe}{I} and \ion{Fe}{II} can be found in Table\,\ref{table:abundances_all}. The stars for which the manual procedure was used are indicated with the superscript (a) and in the table notes.

\subsection{Abundances of other elements via the equivalent width}\label{EW}

Following \cite{2022biazzo} and \cite{2024filomeno}, we focused on a few elements whose ratios proved to be useful diagnostics for studying the composition of the planets and for models of planet formation and radial migration processes. Namely, these elements are C, O, Mg, Si, S, Ti, and Ni (for Ti, we considered the neutral and ionised species). We measured their abundances via the EWs, and fixing the stellar parameters to the values found in the previous step. Details on line selection can be found in \cite{2022biazzo}, while we report the full line list in Table\,\ref{tab:linelist}. In particular, we derived the O abundances via the NIR triplet at 7770\,\AA, and we applied the non-LTE (NLTE) corrections from \cite{2019amarsi}.

The abundance ratios computed with respect to the solar scale in \cite{2022biazzo} are reported in Table \ref{table:abundance_all} where the uncertainties $\sigma$ consider the EW scatter and the parameters uncertainties summed in quadrature. In particular, for Ti we measured the abundances of the neutral and ionised lines, an additional confirmation that our inferred \logg values are correct.

\subsection{Abundances of other elements via spectral synthesis}\label{synth}

In addition to the EWs, we also used the spectral synthesis technique for some elements. 
As already noted in \cite{2020baratella_gaps}, C abundances derived from atomic lines show a strong correlation with \teff and activity, with values even +1.0 dex over the expected solar value for the coolest and most active stars. A similar trend (with \teff) was also observed in \cite{2021delgado} and \cite{2022biazzo}. This behaviour is not observed for C derived with the CH molecular band around 4300\,\AA. We therefore derived C abundances using both diagnostics and applied NLTE corrections to the atomic lines from \cite{2019amarsi}. In Table\,\ref{table:abundances_all} we report the abundance of C as the weighted mean\footnote{The weighting is the inverse variance computed as $w_i=1/\sigma_i^2$ where $\sigma_i$ is the uncertainty of each indicator.} value when the difference between $\log (C)$ from atomic lines and from the CH band is lower than the error on the difference (computed as the quadratic sum of the individual uncertainties). Otherwise, the C abundance comes from the CH band only, indicated with an (s) in Table\,\ref{table:abundances_all}. 

Regarding O, we also measured the abundance using the {\ion{O}{I}} 6300\,\AA\, line via spectral synthesis to account for the blend with the nearby Ni line. We notice that this line is forming in LTE, so the NLTE corrections are negligible. When VIS and NIR diagnostics were both present, we considered the weighted mean as the final O abundance, as the agreement between the two is excellent in most cases. When the discrepancy between the two was larger than the errors \citep[mainly for the coolest stars in the sample;][]{2014nissen}, we considered the value obtained from the synthesis ((s) in Table\,\ref{table:abundances_all}). This is because the NIR triplet can yield anomalous over-estimated abundances in cool, active dwarfs \citep{2006schuler}. Recently, a variation of the triplet in the Sun over its 10-year long activity cycle has also been demonstrated \citep{2026pietrow}, even though the effect on stars cooler and more active than the Sun is still to be demonstrated. In this sense, for WASP-69 we report the O abundance from the synthesis. The only exception to this selection is HAT-P-11, for which we only have the NIR value.  

Finally, N was derived from the synthesis of the 4215\,\AA\, CN feature using previously measured C and O abundances and the line list (with corresponding isotopic ratios) from \cite{2014sneden}. However, we were able to measure N for only a handful of stars, as this band is highly sensitive to S/N. 
Even in this case, the abundance ratios for the elements analysed via spectral synthesis were computed with respect to the solar scale in \cite{2022biazzo}.

\begin{table*}
\renewcommand\arraystretch{1.0}
\caption{Individual abundances of key elements.}
\setlength\tabcolsep{6pt}
\label{table:abundances_all}
\centering
\resizebox{\textwidth}{!}{
\begin{tabular}{lccccccccccr}
\toprule
Star & [C/H] & [N/H] & [O/H] & [Mg/H] & [S/H] & [Si/H] & [Ti/H] & [Ti\,\textsc{ii}/H] & [Fe\,\textsc{i}/H] & [Fe\,\textsc{ii}/H] & [Ni/H] \\
\hline
\midrule
  HAT-P-1 & $0.00\pm0.04$ & $-0.09\pm0.2$ & $-0.03\pm0.04$ & $0.07\pm0.05$ & $0.06\pm0.12$ & $0.14\pm0.03$ & $0.11\pm0.05$ & $0.16\pm0.05$ & $0.13\pm0.08$ & $0.13\pm0.07$ & $0.12\pm0.03$ \\
  HAT-P-11 & $0.00\pm0.10$ (s) & - & $0.28\pm0.12$ & $0.16\pm0.07$ & $0.51\pm0.15$ & $0.28\pm0.06$ & $0.22\pm0.15$ & $0.25\pm0.07$ & $0.18\pm0.03$ & $0.17\pm0.11$ & $0.30\pm0.04$ \\
  HAT-P-33 & $-0.18\pm0.05$ & - & - & $0.01\pm0.08$ & - & $0.06\pm0.05$ & $0.09\pm0.05$ & $0.03\pm0.07$ & $0.04\pm0.03$ & $0.04\pm0.06$ & $-0.02\pm0.04$ \\
  HAT-P-47 & $-0.09\pm0.06$ & - & - & $-0.04\pm0.08$ & - & $0.07\pm0.04$ & $0.05\pm0.10$ & $0.09\pm0.08$ & $0.07\pm0.10$ & $0.07\pm0.10$ & $-0.05\pm0.07$ \\
  HAT-P-67 & $-0.09\pm0.05$ (s) & - & - & - & - & $0.25\pm0.13$ & - & - & $0.06\pm0.06$ & $0.06\pm0.07$ & $-0.07\pm0.10$ \\
  HD\,80606 & $0.26\pm0.06$ & $0.55\pm0.15$ & $0.27\pm0.06$ (s) & $0.33\pm0.08$ & $0.37\pm0.11$ & $0.36\pm0.02$ & $0.34\pm0.07$ & $0.43\pm0.08$ & $0.37\pm0.10$ & $0.37\pm0.10$ & $0.44\pm0.04$ \\
  HD\,189733 & $-0.20\pm0.08$ (s) & $-0.22\pm0.2$ & $-0.15\pm0.05$ (s) & $-0.10\pm0.06$ & $0.15\pm0.15$ & $0.03\pm0.05$ & $0.09\pm0.12$ & $0.10\pm0.09$ & $0.00\pm0.10$ & $0.00\pm0.11$ & $0.01\pm0.04$ \\
  HD\,209458 & $-0.16\pm0.05$(s) & $-0.12\pm0.2$ & $-0.10\pm0.01$ & $-0.06\pm0.04$ & $-0.01\pm0.11$ & $0.01\pm0.03$ & $0.02\pm0.06$ & $0.07\pm0.06$ & $0.03\pm0.10$ & $0.03\pm0.06$ & $-0.03\pm0.04$ \\
  HD\,332231 & $-0.14\pm0.07$(s) & - & $0.04\pm0.1$ (s) & $0.02\pm0.04$ & $0.06\pm0.14$ & $0.05\pm0.03$ & $0.03\pm0.04$ & $0.11\pm0.05$ & $0.04\pm0.08$ & $0.03\pm0.08$ & $0\pm0.023$ \\
  KELT-3 & $-0.01\pm0.04$ & - & $-0.01\pm0.12$ (s) & $0.03\pm0.04$ & - & $0.11\pm0.03$ & $0.07\pm0.06$ & $0.14\pm0.06$ & $0.10\pm0.08$ & $0.10\pm0.09$ & $0.05\pm0.04$ \\
  KELT-4 & $-0.19\pm0.05$ & - & $-0.19\pm0.1$ (s) & $-0.15\pm0.054$ & $-0.22\pm0.03$ & $-0.08\pm0.03$ & $-0.09\pm0.06$ & $-0.08\pm0.05$ & $-0.09\pm0.07$ & $-0.09\pm0.06$ & $-0.14\pm0.04$ \\
  KELT-8 & $0.10\pm0.04$ & $0.14\pm0.2$ & $0.00\pm0.04$ & $0.23\pm0.07$ & $0.19\pm0.11$ & $0.27\pm0.03$ & $0.25\pm0.06$ & $0.29\pm0.06$ & $0.26\pm0.09$ & $0.25\pm0.09$ & $0.28\pm0.03$ \\
  WASP-12 & $0.02\pm0.05$ & - & $-0.01\pm0.03$ & $0.10\pm0.04$ & $0.13\pm0.14$ & $0.18\pm0.04$ & $0.17\pm0.06$ & $0.23\pm0.07$ & $0.18\pm0.08$ & $0.18\pm0.07$ & $0.14\pm0.04$ \\
  WASP-127 & $-0.39\pm0.05$(s) & $-0.43\pm0.2$ & $-0.09\pm0.04$ & $-0.16\pm0.04$ & $-0.18\pm0.07$ & $-0.18\pm0.02$ & $-0.14\pm0.05$ & $-0.13\pm0.04$ & $-0.21\pm0.06$ & $-0.21\pm0.06$ & $-0.26\pm0.02$ \\
  WASP-35 & $-0.34\pm0.06$(s) & - & $-0.15\pm0.03$ & $-0.16\pm0.03$ & $-0.15\pm0.1$ & $-0.09\pm0.04$ & $-0.13\pm0.05$ & $-0.09\pm0.05$ & $-0.13\pm0.07$ & $-0.14\pm0.06$ & $-0.18\pm0.02$ \\
  WASP-69 & $0.01\pm0.15$ (s) & - & $0.08\pm0.10$ (s) & $0.27\pm0.04$ & $0.48\pm0.13$ & $0.42\pm0.04$ & $0.37\pm0.09$ & $0.46\pm0.07$ & $0.28\pm0.03$ & $0.26\pm0.07$ & $0.44\pm0.04$ \\
  WASP-76 & $0.19\pm0.04$ & - & $0.13\pm0.03$ & $0.23\pm0.06$ & $0.29\pm0.09$ & $0.35\pm0.03$ & $0.39\pm0.05$ & $0.45\pm0.06$ & $0.36\pm0.07$ & $0.36\pm0.10$ & $0.38\pm0.03$ \\
\bottomrule
\end{tabular}
}
\begin{tablenotes}
    \small
 \item{Notes: The abundances were derived with the EW method, except those marked with (s), which were derived with spectral synthesis.}
\end{tablenotes}
\label{table:abundance_all}
\end{table*}

\section{Results}\label{res}

\subsection{Atmospheric parameters and [Fe/H]: Comparison with the literature}\label{input}

In this section, we summarise the main results of the comparison of our atmospheric parameters and abundances with the input values, the Ariel sample, and the solar neighbourhood. The complete description, together with the corresponding figures, is given in Appendix~\ref{comparison}.

In order to check the robustness of our method, we compared our spectroscopically derived stellar parameters with the initial values described in Sect.~\ref{q2} (Fig.\,\ref{fig:input_spec}). To quantify the agreement, we measured the mean difference between spectroscopic and photometric parameters ($\Delta$) and its associated standard deviation ($\sigma$). We found that $\Delta T_{\mathrm{eff}} \pm \sigma=4\pm56$\,K, $\Delta \log g \pm \sigma=-0.02\pm0.11$\,dex, and $\Delta \mathrm{V}_t \pm \sigma=0.17\pm0.16$\,\kms. In general, the agreement is remarkable, with the discrepancies comparable (or even lower) than the typical uncertainties obtained with the EW method, with some exceptions discussed in Appendix~\ref{ariel parameters}.

The mean [Fe/H] of our sample is +0.10$\pm$0.16, with the uncertainty being the standard deviation. Our analysed stars are mostly on the metal-rich side, with a few exceptions of sub-solar Fe abundances (Fig.\,\ref{fig:feh_teff}). This is not surprising, as the sample consists of stars with orbiting giant planets, where this type of relation have been extensively confirmed (e.g. \citealt{2005fischer,2006gonzalez,2019adibekyan}). Since atmospheric parameters and abundances are interdependent in this type of analysis, we checked for residual trends of [Fe/H] with the stellar parameters using the Spearman rank correlation coefficient (defined as $\rho_{\mathrm{s}}$, and with corresponding $p$ value). The correlation between [Fe/H] and \teff\ is not statistically significant ($\rho_{\mathrm{s}} = -0.20$, $p = 0.45$, $N = 17$), and the same holds for \logg\ ($\rho_{\mathrm{s}} = 0.38$, $p = 0.13$) and V$_t$ ($\rho_{\mathrm{s}} = -0.26$, $p = 0.31$). We therefore find no evidence of significant parameter-dependent systematics in our analysis, assuming $\alpha = 0.05$.

Some of the stars in our sample have been analysed by the Ariel Stellar Characterisation working group\footnote{\url{https://sites.google.com/inaf.it/arielstellarcatalogue/}} with techniques similar to the ones used in our work (see \citealt{2022A&A...663A.161M} and \citealt{2025tsantaki}). In general, we found good agreement between the two samples in the atmospheric parameters, though there are some outliers (Fig.\,\ref{fig:ariel_param}, Appendix~\ref{ariel comparison}). For the abundance ratios [C/Fe], [N/Fe], and [O/Fe], we note remarkable agreement for N and O, and a slight offset in the C abundances, with our sample, on average, more C-poor than the Ariel sample.
In general, there is also a good agreement with the chemical composition of the solar neighbourhood (Fig.\,\ref{fig:xh_feh}, Appendix~\ref{ariel abundances}).
\par

\subsection{The GAPS sample}\label{gaps_sample}

In the following sections, we refer to the GAPS sample as the total stars we analysed and those in \cite{2022biazzo} and in \cite{2024filomeno} for a total of 55 stars. 
The \cite{2022biazzo} sample consists of old FGK dwarf stars with known transiting planets, with the exception of XO-2S, which is a wide binary with RV-only detected planets. The planet sample mainly consists of hot Jupiters, with HAT-P-26 hosting a Neptune-like planet. The stars are also more metal-rich than the Sun. On the other hand, the stellar sample in \cite{2024filomeno} is made of mainly young (age less than 1 Gyr) GK dwarfs of solar metallicity. All stars host at least one planet, from  Earth-sizes and sub-Neptune- to Jupiter-like planets, making this sample more heterogeneous compared to the \cite{2022biazzo} one. In comparison, the 17 newly analysed stars mostly host hot Jupiter, together with a few hot Saturn- and Neptune-mass planets (e.g. WASP-69\,b, HAT-P-11\,b) and two warm giants (HD\,80606\,b, HD\,332231\,b).

\begin{figure}
    \centering
    \includegraphics[width=\linewidth]{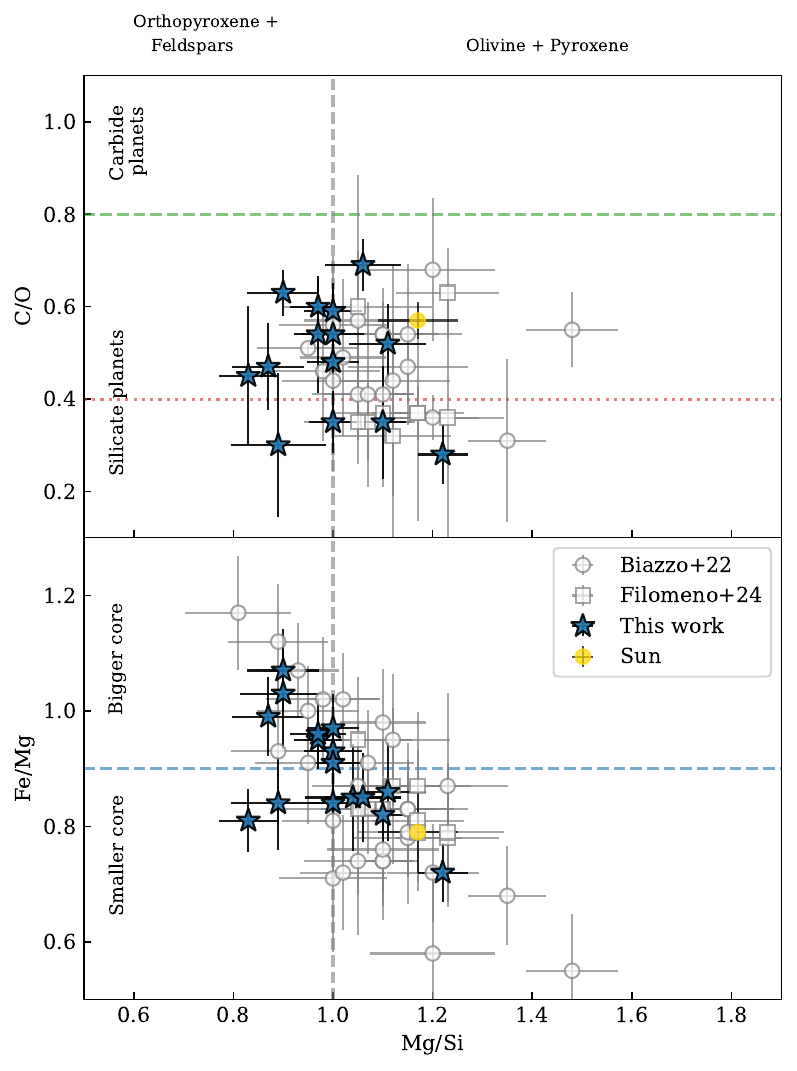}
    \caption{C/O (upper panel) and Fe/Mg (lower panel) vs. Mg/Si. The dashed horizontal lines at C/O=0.4 (red) and 0.8 (green), and the vertical line at Mg/Si=1 (grey) are taken from \cite{2018suarez}, while the horizontal blue dashed line at Fe/Mg = 0.9 is taken from \cite{2022wang}. }
    \label{fig:mgsi_co}
\end{figure}

For each star we computed several linear X/Y\footnote{X/Y$=10^{A(X)}/10^{A(Y)}$, with A(X) being the abundance in logarithmic scale $\log_{10}(N_X/N_H)$} ratios. In particular, we focus on ratios that trace the composition of planet-building material and planet formation: the refractory ratios Mg/Si and Fe/Mg, the volatile ratios C/O, N/O, and C/N, and the volatile-to-refractory ratios C/Si, O/Si, C/S, and O/S. We treated S as a refractory tracer: although its condensation temperature ($T_{\mathrm{cond}}\simeq$664\,K, \citealt{2003lodders}) places it among the moderately volatile elements in stellar studies, most of S is locked in refractory solids in protoplanetary discs \citep{2019kama,2021ApJturrini}. The values for the individual stars can be found in Table\,\ref{tab:XY_ratios}.
In Fig.~\ref{fig:mgsi_co} we show C/O (top panel) and Fe/Mg (bottom panel) as a function of Mg/Si. C/O could be measured for 74.5$\%$ of our stars: 32$\%$ of them have C/O $<0.4$ and the remaining ones have $0.4\leq$ C/O $<0.8$ (thresholds from \citealt{2018suarez}), indicating that the solids in their protoplanetary discs are expected to be silicate-dominated. Mg/Si is available for all stars but one. Of these, 63$\%$ have Mg/Si $>1$, suggesting that the condensed solids in the disc are dominated by a mixture of olivine and pyroxene, while 26$\%$ have Mg/Si $<1$, suggesting a mineralogy dominated by orthopyroxene and feldspars, and the remaining 11$\%$ have Mg/Si $\simeq1$. Giant planets forming in these systems would therefore accrete predominantly silicate refractory material. Stellar abundances therefore provide a useful reference for interpreting the refractory and volatile-to-refractory abundance ratios measured in planetary atmospheres, although these ratios may differ from the stellar values depending on the planet's formation and evolutionary history (e.g. \citealt{2021lothringer}). Should rocky planets form in these environments, they would be expected to be silicate-dominated, and those around the 37$\%$ of stars with Fe/Mg $>0.9$ would have larger iron core mass fractions than the Earth \citep{2020spaargaren, 2022wang}. 

The trend between [Mg/Si] and [Fe/H] is shown in Fig.\,\ref{fig:mgsi_feh}. The Spearman correlation coefficient confirms the trend to be statistically significant (the coefficient of the correlation and the $p$ values are reported in the figure): more metal-rich stars tend to have lower [Mg/Si]. This is a natural consequence of the Galactic evolution: Mg is produced almost exclusively by core-collapse supernovae (SNe) and released in the inter-stellar medium on short timescales, whereas Si also has a non-negligible contribution from SNe~Ia, which enrich the interstellar medium with a time delay \citep{2021matteucci}. As [Fe/H] increases due to SN~Ia enrichment, also Si therefore increases relative to Mg, and [Mg/Si] decreases. Overall, the sample is not $\alpha-$enriched relative to solar: the median [Mg/Fe] and [Si/Fe] are $-0.03$ and $+0.01$\,dex, respectively, with no star exceeding $+0.25$\,dex. The sample is also homogeneous in [Mg/Si] at a given [Fe/H]: the residuals around the linear trend defined by the older stars have an rms of 0.05\,dex, smaller than the median uncertainty on [Mg/Si] (0.09\,dex), meaning the sample is chemically homogeneous. The young stars ($<1$\,Gyr, $N=7$) lie on average $+0.045$\,dex above the trend defined by the older stars (N=46), a difference that is not statistically significant (Mann--Whitney U test, $p=0.06$) and corresponds to about half the typical uncertainty. We note, however, that all young stars belong to the \citet{2024filomeno} subsample, so that age and subsample effects cannot be disentangled.

\begin{figure*}[t]
    \centering
    \includegraphics[width=15cm]{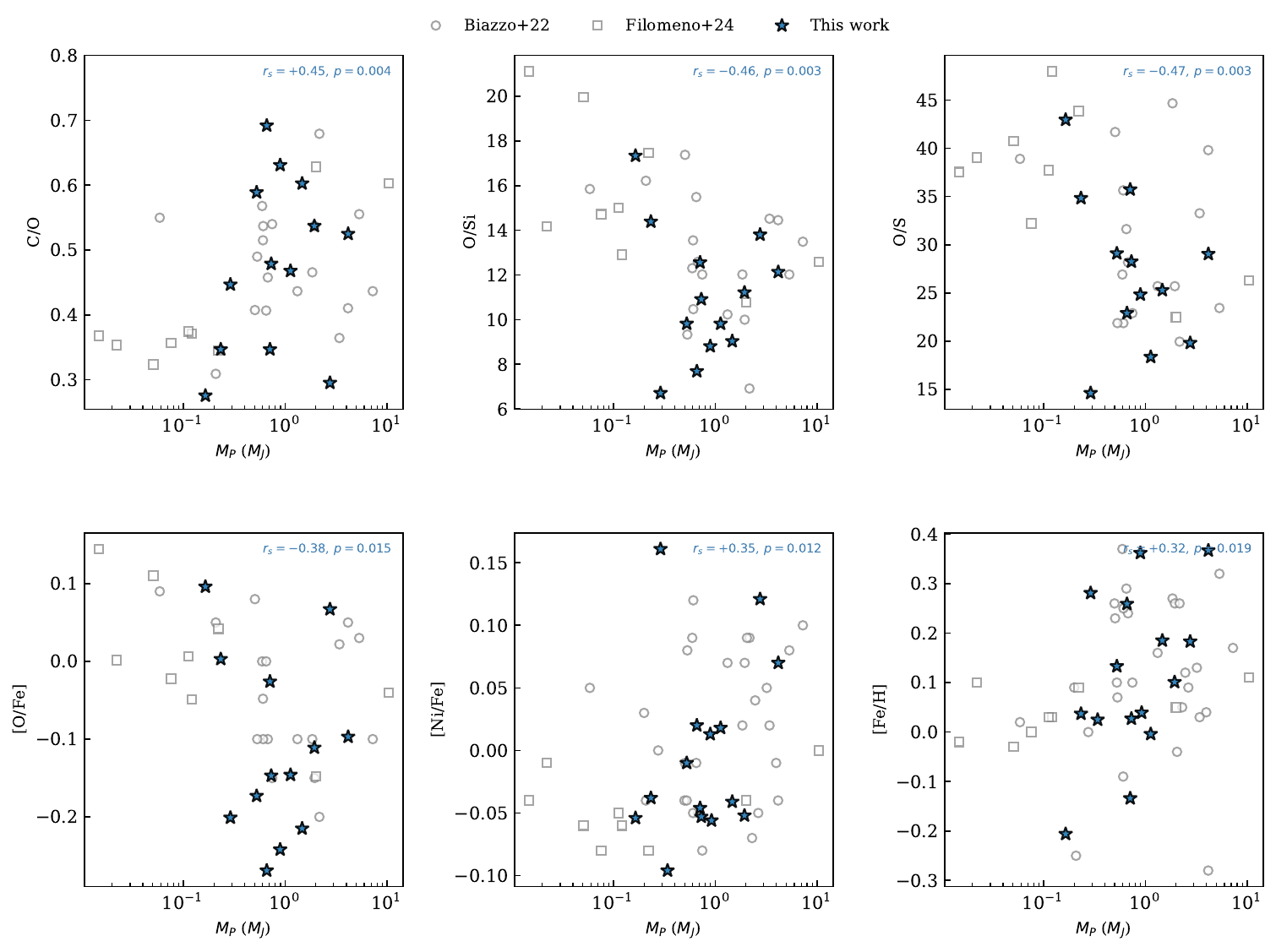}
    \caption{Distribution of various key abundance ratios as a function of the total mass M$_P$ (M$_J$) of the planetary system, as computed in \cite{2024filomeno}. The x-axis is in logarithmic scale to improve visualisation. The top row shows the three X/Y vs. M$_P$ panels, and the bottom row shows the [X/Fe] ratios and [Fe/H] as a function of M$_P$. The Spearman correlation coefficient and $p$ value are reported in the top right corner of each panel. The figure only shows the statistically significant trends, with a $p-$value threshold of 0.05. }
    \label{fig:Ofe_co_mgsi_mp}
\end{figure*}

Figure\,\ref{fig:Ofe_co_mgsi_mp} shows the distribution of several key abundance ratios as a function of the total mass  M$_P$ (M$_J$) of the planetary system\footnote{The masses are retrieved from \url{https://exoplanetarchive.ipac.caltech.edu}.} (computed following \citealt{2024filomeno}). In the top row we reported the linear trends X/Y, while in the bottom line the [X/Fe] and [Fe/H]. 
The figure displays only statistically significant trends, considered as such when the Spearman $p$ value is below 0.05; the corresponding $\rho_{\mathrm{s}}$ and $p$ values are reported in each panel. Our data show that [O/Fe], O/Si, and O/S decrease with M$_P$, while C/O, [Ni/Fe], and [Fe/H] increase with M$_P$. Conversely, [C/Fe] shows a flat distribution with planetary mass ($\rho_{\mathrm{s}} = 0.09$, $p = 0.52$, $N = 50$). 
Focusing on the 40 stars with O abundance, we found that [O/H] shows no trend with M$_P$ ($\rho_{\mathrm{s}}=0.05$ $p = 0.78$), whereas [Fe/H], [Si/H], [S/H], [C/H], and [Ni/H] ($p < 0.04$) increase with M$_P$. This means that the [O/Fe], O/Si, and O/S trends with M$_P$ are mainly due to the increase of the Fe, Si, and S abundances, and not to a lower O abundance. Since [O/Fe] depends on [Fe/H] through Galactic chemical evolution (GCE), we examined the influence of GCE on the [O/Fe]--M$_P$ distribution. Following \cite{2013gonzalez}, we computed the linear fit between [O/Fe] and [Fe/H] and the residuals $\Delta\mathrm{[O/Fe]} = \mathrm{[O/Fe]} - (-0.30\,\mathrm{[Fe/H]} - 0.02)$ for each star, and we measured the Spearman rank correlation between the residuals and M$_P$. However, this correction removes the metallicity dependence of [O/Fe] only, while M$_P$ also correlates with [Fe/H] in our sample. We therefore also computed the partial Spearman correlation between [O/Fe] and M$_P$ at fixed [Fe/H], which removes the dependence on metallicity from both quantities, that is, it compares stars of similar [Fe/H]. In both cases, the trend becomes weaker than the raw one ($\rho = -0.29$, $p = 0.069$ for the residuals; $\rho = -0.25$, $p = 0.13$ for the partial correlation) and appears to be no longer statistically significant. The [O/Fe]-M$_P$ trend therefore cannot be separated from the metallicity dependence of both quantities in our sample. For C/O, O/Si, and O/S, all trends also weaken: the partial Spearman correlations indeed give $p = 0.056$, 0.044 and 0.026, respectively, so that only O/Si and O/S remain marginally significant.

\begin{figure*}[t]
    \sidecaption
    \includegraphics[width=12cm]{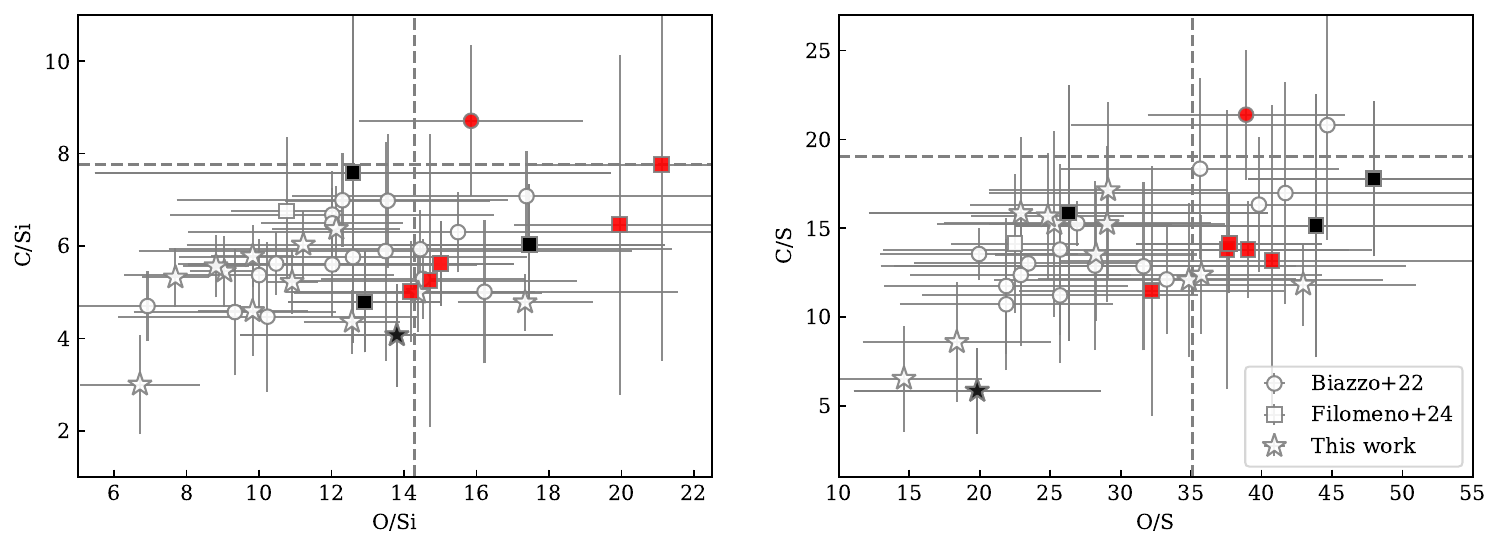}
    \caption{C/Si vs. O/Si (left panels) and C/S vs. O/S (right panels) for the three samples as indicated in the legend. The symbols are colour-coded according to M$_P$. The red filled symbols indicate stars with only low-mass planets (M$_P<30\mathrm{M}_{\oplus}$), and the black filled symbols represent stars with low-mass and giant planets. The empty symbols are stars hosting giant planets (M$_P>30\mathrm{M}_{\oplus}$). The grey dashed lines represent the solar values as computed from the abundances in \cite{2022biazzo}. }
    \label{fig:co_S_si}
\end{figure*}

Figure\,\ref{fig:co_S_si} shows the volatile-to-refractory C/Si vs. O/Si (left panel) and C/S vs. O/S (right panel) distributions. In this case, we adopted the same convention as \cite{2024filomeno} and colour-coded the symbols according to the planetary masses: red symbols represent stars hosting low-mass planets (M$_P < 30\,\mathrm{M}_{\oplus}$), while black symbols represent stars hosting low-mass and giant planets. Since C and O both scale with metallicity, and C/Si and O/Si (as well as C/S and O/S) share the same denominator, these ratios are expected to be correlated. Such correlations may therefore reflect the underlying abundance trends rather than independent information about planet formation or composition. The stars hosting only low-mass planets, however, lie at higher O/Si and O/S than the rest of the sample (Mann--Whitney $p = 0.003$ and 0.027, respectively), while their C/Si and C/S are similar ($p = 0.17$ and 0.82). These stars are thus O-rich relative to Si and S, but not C-rich, consistent with the trends of O/Si and O/S with M$_P$, and subject to the same caveat, as five of these six systems belong to the \cite{2024filomeno} subsample.

To build a statistically meaningful sample, we combined the three subsamples, which were analysed with a similar method. The combination, however, introduces some biases. The planets in our sample and in \cite{2022biazzo} are mainly giants orbiting stars older than 2 Gyr, while the \cite{2024filomeno} subsample includes a variety of architectures, whose stars are mostly younger than 1 Gyr. When the subsamples are analysed separately, no significant trend is found in our sample nor in \cite{2022biazzo}, while \cite{2024filomeno} shows marginal trends for O/Si and [O/Fe] ($p \sim$  0.04–0.05, $N$ = 9). Excluding this subsample, none of the trends appears to be significant ($p$ > 0.17). Planet type, and stellar age therefore cannot be disentangled with the present sample. In addition, the O abundances that are dominated by the \ion{O}{I} triplet measurements might be sensitive to stellar activity, but in young stars this effect remains to be quantified \citep{2026pietrow}.

\setlength{\tabcolsep}{6.3pt}
\begin{table*}[ht!]
\caption{Stellar, planetary, and normalised elemental ratios.}
\label{tab:planets_and_stars}
\small
\begin{tabular}{lcccccccccc}
\toprule
Star & C/N$_{\star}$ & C/O$_{\star}$ & \multicolumn{1}{c|}{N/O$_{\star}$} & C/N$_{\mathrm{P}}^{(a)}$ & C/O$_{\mathrm{P}}$ & \multicolumn{1}{c|}{N/O$_{\mathrm{P}}$} &  C/N$^*$ & C/O$^*$ & N/O$^*$\\
\hline
\midrule
HAT-P-1 & $3.63\pm0.20$ & $0.59\pm0.06$ & \multicolumn{1}{c|}{$0.16\pm0.20$} & 2.73 & $0.41\pm0.37$ & \multicolumn{1}{c|}{$0.15\pm0.26$} & $0.75\pm0.20$ & $0.69\pm0.38$ & $0.94\pm0.33$ \\
HAT-P-11$^*$ & $\sim2.14$ & $0.30\pm0.16$ & \multicolumn{1}{c|}{$\sim0.14$} & 6.30 & $0.82\pm0.16$ & \multicolumn{1}{c|}{$0.13\pm0.33$} & $\sim2.94$ & $2.73\pm0.22$ & $\sim0.93$\\
HD\,189733 & $3.02\pm0.22$ & $0.47\pm0.09$ & \multicolumn{1}{c|}{$0.15\pm0.21$} & 3.13 & $0.47\pm0.18$ & \multicolumn{1}{c|}{$0.15\pm0.26$} & $1.04\pm0.22$ & $0.98\pm0.21$ & $1.00\pm0.33$\\
&&&&&$0.41\pm0.14^{(b)}$&&&&\\
HD\,209458 & $2.63\pm0.21$ & $0.48\pm0.05$ & \multicolumn{1}{c|}{$0.18\pm0.20$} & 2.63 & $0.50\pm0.17$ & \multicolumn{1}{c|}{$0.19\pm0.23$} & $1.00\pm0.21$ & $1.04\pm0.18$ & $1.05\pm0.30$\\
&&&&&$0.11\pm0.47^{(c)}$&&&&\\
WASP-12$^*$ & $\sim4.37$ & $0.60\pm0.06$ & \multicolumn{1}{c|}{$\sim0.14$} & 2.80 & $0.42\pm0.24$ & \multicolumn{1}{c|}{$0.15\pm0.29$} & $\sim0.64$ & $0.70\pm0.24$ & $\sim1.07$\\
HAT-P-12$^{(d)}$ & $2.09\pm0.16$ & $0.31\pm0.18$ & \multicolumn{1}{c|}{$0.15\pm0.16$} & $5.33\pm0.18$ & $0.80\pm0.15$ & \multicolumn{1}{c|}{$0.15\pm0.10$} & $2.55\pm0.24$ & $2.58\pm0.23$ & $1.00\pm0.19$\\
WASP-10$^{(d)}$  & $2.00\pm0.21$ & $0.37\pm0.18$ & \multicolumn{1}{c|}{$0.19\pm0.18$} & $6.31\pm0.32$ & $0.82\pm0.30$ & \multicolumn{1}{c|}{$0.13\pm0.10$} & $3.16\pm0.38$ & $2.22\pm0.35$ & $0.68\pm0.21$\\
HAT-P-26$^{(d)}$ & $3.80\pm0.15$ & $0.55\pm0.12$ & \multicolumn{1}{c|}{$0.14\pm0.12$} & $1.79\pm0.16$ & $0.25\pm0.13$ & \multicolumn{1}{c|}{$0.14\pm0.10$} & $0.47\pm0.22$ & $0.45\pm0.18$ & $1.00\pm0.16$\\
WASP-39$^{(d)}$  & $3.73\pm0.12$ & $0.51\pm0.12$ & \multicolumn{1}{c|}{$0.14\pm0.14$} & $1.73\pm0.16$ & $0.26\pm0.12$ & \multicolumn{1}{c|}{$0.15\pm0.10$} & $0.46\pm0.20$ & $0.51\pm0.17$ & $1.07\pm0.17$\\

\bottomrule
\end{tabular}
\tablefoot{Columns 2 to 4 list the stellar ratios we derived, Cols. 5 to 7 list the planetary ratios from \citealt{2021kawashima} (HST/WFC3 and \textit{Spitzer} transmission spectra), and Cols. 8 to 10 list the normalised ratios. $^*$ indicates no determination of stellar N. To obtain an estimate of the stellar C/N and N/O ratios, we considered [N/H] to be the same as [O/H] because O is the nearest volatile element to N (see \citealt{2022biazzo} for the detailed explanation); $^{(a)}$: this column was computed as C/N$_{\mathrm{P}}$ = C/O$_{\mathrm{P}}$/ N/O$_{\mathrm{P}}$, since there is no estimate of this ratio in \citealt{2021kawashima}; $^{(b)}$ updated value from \cite{2025zhang} obtained with JWST/NIRCam data; $^{(c)}$ updated value from \cite{2024xue} using the transmission spectrum  with JWST/NIRCam; $^{(d)}$: the last four targets are taken from Table 7 of \cite{2022biazzo}, where a similar approach for the C/N and N/O values was adopted.}

\end{table*}

\begin{figure*}[t]
    \sidecaption
    \includegraphics[width=12cm]{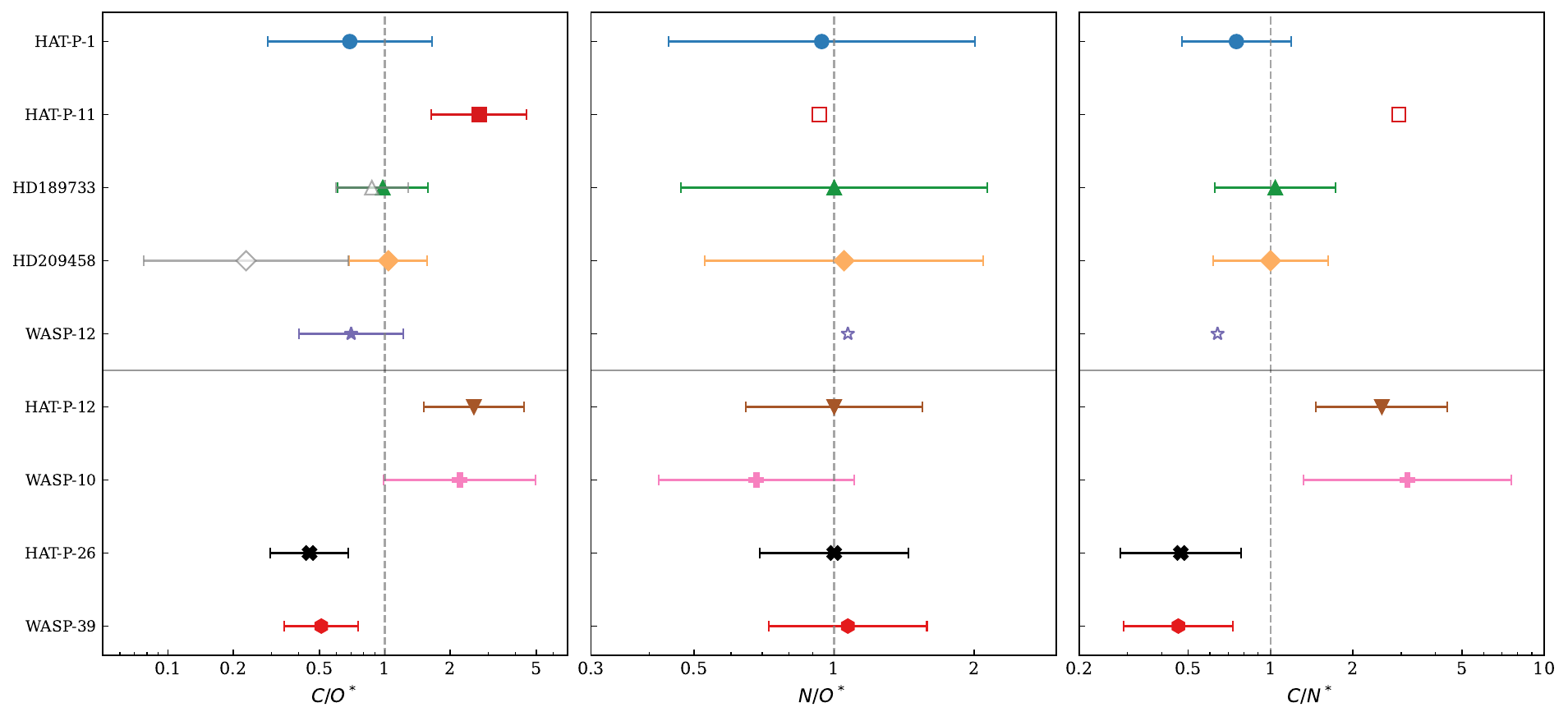}
    \caption{Distribution of the normalised X/Y$^*$, as reported in Table \ref{tab:planets_and_stars}. The vertical grey dashed line represents equal planetary and stellar values (X/Y$^*$ = 1). The light grey empty symbols of C/O$^*$ for HD\,189733 and HD\,209458 are taken from the JWST results published in \cite{2025zhang} and \cite{2024xue}, respectively. The coloured empty symbols indicate stellar ratios involving N for which [N/H] is assumed equal to [O/H] (HAT-P-11 and WASP-12); no uncertainties are shown for these ratios. The values for HAT-P-12, WASP-10, HAT-P-26, and WASP-39 are taken from \cite{2022biazzo}. } 
    \label{fig:planets_and_stars}
\end{figure*}

\section{Discussion} \label{discussion}

The abundances of refractory and volatile elements in planet host stars is pivotal to study exoplanetary formation and their atmosphere composition. Refractory elements (such as Mg, Si, Ti, Fe, and Ni) have condensation temperature $T_{\mathrm{cond}}>1000$\,K, condensing in solid and rocky material basically everywhere in a protoplanetary disc. Instead, volatile elements (such as C, N, and O) have lower $T_{\mathrm{cond}}$ remaining in gaseous form if inside the snowline, and forming ices beyond it \citep{2003lodders}. Sulfur, despite its intermediate $T_{\mathrm{cond}}$, is mostly locked in refractory solids (as supported by Solar System bodies, \citealt{2019altwegg}). The stellar abundances can then be used as proxy of the primordial elemental composition of the disc from  which planets form. In particular, stellar abundance ratios of key elements can give constraints on the composition of the rocky material from which terrestrial planets form (e.g. Mg/Si, and Fe/Si), the iron content of refractory building blocks, and, in turn, the potential iron core mass fraction of rocky planets (e.g. Fe/Mg), and on the potential interior composition of planets, including carbon-rich versus silicate-dominated compositions (e.g. C/O). Ratios involving other elements, such as N/O and S/O, can further inform constraints on the volatile inventory and volatile-to-rock ratio, respectively, and the atmospheric composition of planets. 

In this section, we compare the stellar abundances with published values of planetary abundance ratios and use them as the basis for population synthesis investigations. In performing this comparison, we focused on giant planets and followed the framework developed by  \citep{2021ApJturrini,Pacetti2022,Pacetti2026}, assuming a) that the gaseous planetary envelope can be treated as a single homogeneously mixed layer, and b) that the atmospheric composition reflects this homogeneously mixed layer. 
The second assumption is reasonable since interior mixing proceeds inward across the gaseous envelope \citep{Knierim2024}, meaning that the planetary atmosphere and the outermost envelope layers are homogenised first. As discussed by \cite{Knierim2024}, however, assumption a) represents only one possible end state of interior evolution. Since the degree of interior mixing that giant planets can achieve depends on their unknown initial thermodynamic state, it is possible for giant planets to possess an outer homogeneously mixed layer which accounts for only a fraction of the total envelope mass. In principle, the extent of the interior mixing can be constrained indirectly by comparing the metallicity resulting from the mass-radius relationship of giant planets and the observationally constrained atmospheric metallicity \citep{Knierim2025}, but such constraints are affected by the uncertainties in the knowledge of the equations of states of the planetary envelope.

\subsection{Comparison of the chemical compositions of stars and planets}

\begin{figure*}[t]
    \sidecaption
    \includegraphics[width=12cm]{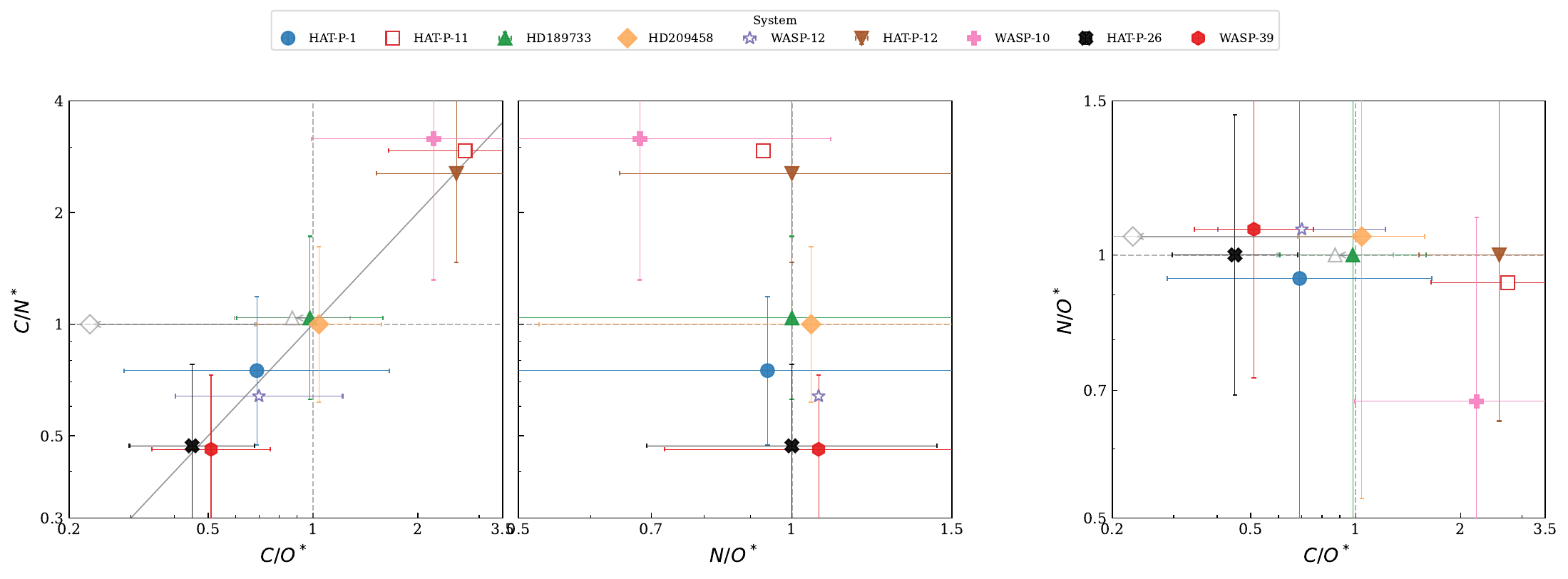}
    \caption{Comparison of pairs of normalised X/Y$^*$. The values are taken from Table \ref{tab:planets_and_stars}. The vertical and horizontal grey dashed lines represent the stellar values. The symbols are the same as in Fig.\ref{fig:planets_and_stars}.}
    \label{fig:CN_CO_NO_star_planet}
\end{figure*}

Under the assumptions discussed above, the atmospheric C/N, C/O, and N/O ratios can be used to trace the formation history of giant planets \citep[e.g.][]{2021ApJturrini,Pacetti2022,Pacetti2026}. Because of their different volatility, the three elements condense at different distances from the central star: O is incorporated into solids already in the inner disc, N remains in the gas phase out to the outermost regions, and C shows an intermediate behaviour. Moving outwards, the disc gas therefore becomes progressively enriched in N relative to C and O, while the solids become C- and O-rich. In discs whose solids are in form of planetesimals, these condensation trends are expected to produce clear cut signatures depending on whether giant planets accrete the bulk of their heavy elements from gas or planetesimals \citep{2021ApJturrini,Pacetti2022,Pacetti2026}. Specifically, in the adopted framework, giant planets that derive the bulk of their heavy elements from solid sources are expected to show super-stellar C/N$^*$ and C/O$^*$, with C/N$^*>$ C/O$^*>$ N/O$^*$. Conversely, giant planets whose heavy elements are shaped by disc gas are expected to show the opposite ordering, N/O$^*>$ C/O$^*>$ C/N$^*$. In presence of large abundances of pebbles, dust grains in the mm-to-cm size range that undergo fast inward drift due to gas drag, the picture is complicated by the enrichment of the gas by ices at the crossing of the snowlines \citep{Pacetti2025,Pacetti2026} and more compositional patterns can emerge, often requiring the interpretation of the planetary ratios on a case by case basis \citep[e.g.][]{2023chachan}. The planetary compositional signatures are best interpreted when normalised to the stellar ones (i.e. as relative enrichments), X/Y$^*$ = $\frac{X/Y_{\mathrm{P}}}{X/Y_{\star}}$, which minimises the biases due to the different host star compositions.

In Table\,\ref{tab:planets_and_stars} we compare the stellar (X/Y$_{\star}$) and planetary (X/Y$_{\mathrm{P}}$) abundance ratios, and present X/Y$^*$. Planetary values were taken from the \citet{2021kawashima} catalogue (pre-JWST HST/WFC3 and \textit{Spitzer} transmission spectra) and, for JWST results, from \citet{2026lothringer} and the ExoAtmospheres database\footnote{\url{https://research.iac.es/proyecto/exoatmospheres/table.php}}. We also include the four systems analysed by \citet{2022biazzo}, adopting their published values and uncertainties, for a total of nine planets. Nitrogen is difficult to measure in stars and planets. In FGK dwarfs the N lines are very weak and the CN band is highly sensitive to the signal-to-noise ratio, so we could measure N only for a handful of targets. For the remaining systems (e.g. HAT-P-11 and WASP-12) we assumed [N/H] = [O/H], with O being the volatile element closest to N \citep{2022biazzo}, and we do not report uncertainties on the resulting stellar and normalised C/N and N/O ratios. We also stress that for HAT-P-11, the O abundance comes from the NIR triplet which can be influenced by the effects discussed in \cite{2026pietrow}. On the planetary side, the spectral coverage of HST/WFC3 and \textit{Spitzer} allows a robust measurement only of H$_2$O, so all elemental abundances other than O bear large uncertainties. Direct information on N is available only for HD\,209458\,b through evidence of NH$_3$; however, since the main 10.5\,$\mu$m NH$_3$ feature lies outside the covered spectral range, this evidence is best interpreted as weak \citep{2021kawashima}. Moreover, the volume mixing ratios in the same work are derived within a hybrid equilibrium/disequilibrium framework in which only H$_2$O, CH$_4$, CO, CO$_2$, NH$_3$, and N$_2$ mix throughout the atmospheric column, and photochemistry is neglected. Since \citet{2021kawashima} do not provide C/N$_{\mathrm{P}}$, we computed it as C/N$_{\mathrm{P}}$ = $\frac{C/O_{\mathrm{P}}}{N/O_{\mathrm{P}}}$.

The distribution of the planet-to-stellar elemental ratios is shown in Fig.\,\ref{fig:planets_and_stars}, where grey empty symbols represent different literature measurements (see Table notes). For HD\,189733\,b and HD\,209458\,b, the updated C/O values differ slightly from those of \citet{2021kawashima}, notably for HD\,209458\,b. Coloured empty symbols in the figure represent the stellar ratios involving N assumed to scale with O. N/O$^*$ is close to unity for most systems. Given the large uncertainties on the stellar and especially the planetary C, N, and O abundances, together with the assumptions adopted for N, the data do not allow a robust distinction between formation scenarios, and the trends discussed below are to be considered indicative only.

Figure\,\ref{fig:CN_CO_NO_star_planet} shows a pairwise comparison of the normalised ratios for the nine planets. The tight correlation between C/N$^*$ and C/O$^*$ is not an independent result: since C/N$^*$ = C/O$^*$/N/O$^*$, it largely reflects N/O$^*\approx1$, which for the systems without stellar N measurements is a direct consequence of the assumption that N scales with O. Moreover, the three systems with measured stellar C, N, and O (HAT-P-1, HD\,189733, and HD\,209458) are consistent with stellar ratios within the uncertainties. We therefore use these trends to illustrate which formation pathways they would point to, rather than to assign a formation scenario to individual planets.

HAT-P-26\,b and WASP-39\,b show a tendency towards sub-stellar C/O and C/N (at the $\sim1.5$--$2\sigma$ level), and HAT-P-1\,b and WASP-12\,b a similar but not significant trend. Such a pattern would be consistent with the accretion of O-rich and C-poor gas. Within the framework of \citet{2021ApJturrini, Pacetti2022, Pacetti2025, Pacetti2026}, one possible explanation is gas accretion between the soot line of refractory organic carbon ($\sim300$--$450$\,K) and the water snowline ($\sim180$\,K). In this region the gas-phase N abundance remains close to stellar, a significant fraction of the C budget is locked in semi-refractory organics, and the sublimation of water and hydrated silicates enriches the gas in O \citep{2021ApJturrini}. Conversely, HAT-P-11\,b and HAT-P-12\,b show similar super-stellar C/N and C/O, broadly consistent with the accretion of gas enriched by the inward drift and sublimation of volatile-rich icy grains. In disc models that largely preserve the molecular composition inherited from the parent cloud (so-called inheritance scenarios), this process can simultaneously enhance C- and O-bearing species in the gas phase \citep{Pacetti2025,Pacetti2026}. WASP-10\,b behaves similarly, with C/N$^*$ slightly above C/O$^*$ and N/O$^*$ slightly below unity, a combination more easily reproduced by chemically reprocessed (reset) disc models; however, all three ratios are consistent with stellar values within about $1\sigma$, and the stellar N and O abundances are not measured. Finally, HD\,189733\,b and HD\,209458\,b are consistent with stellar C/N, C/O, and N/O. This may reflect the accretion of material with nearly stellar proportions, as expected in the innermost disc where volatile and refractory species are vaporised, or a balance between enrichment by volatile-rich gas and accretion of solids. Distinguishing between these scenarios requires measurements of additional refractory elements, which constrain the volatile-to-refractory enrichment of the atmospheres \citep[e.g.][]{Crossfield2023, Pacetti2026}.

Overall, these comparisons illustrate the potential of combining stellar and planetary abundance ratios to trace where and how giant planets accreted their envelopes. They are currently limited by the precision of the planetary retrievals, the lack of direct N (and in some cases O) measurements in the host stars, the heterogeneity of the available planetary analyses, and the uncertainty on the degree of interior mixing of giant planets (i.e. how representative of the bulk composition is the atmospheric composition). Precise and homogeneous determinations of volatile abundances in stars and planets, combined with the comparison between the atmosphere-inferred metallicity and the one provided by the mass-radius relationships, will be essential to turn these qualitative trends into quantitative constraints on planet formation.

\subsection{Population synthesis simulations}

We used the Monte Carlo version of the {\sc GroMiT} planetary population synthesis code  \citep{polychroni2023,polychroni2026} to investigate which classes of gas giant planets (here defined as M$_{p}$ > 30\,M$_{\oplus}$) a stellar system might host, depending on its metallicity, the stellar mass, and the plausible circumstellar disc in which the planets would have formed. The code is based on the pebble accretion model \citep[and references therein]{Johansen2017}. It follows the mass growth and migration path of forming gas giants according to the prescriptions of \citet{johansen2019} for their cores and those of \citet{tanaka2020} for their gas accretion phase. We used the current stellar sample and identified three representative stellar masses ($M_*$) used in the simulations, namely 0.8, 1.2 and 1.6 M$_{\odot}$.  
Furthermore, we investigated two circumstellar disc mass ($M_{d}$) regimes per star: a low-mass disc case equal to 5\% of the stellar mass, and a high-mass disc case corresponding to 10\% of the stellar mass, based on the ranges from the star-disc correlations of \cite{Testi2022}. We leveraged the chemical abundances of the stars analysed above to identify three representative cases, namely HD\,80606, HD\,209458, and WASP-127, characterised by high ([Fe/H] $=+0.37$), solar ($+0.03$), and low ($-0.21$) metallicity, respectively. For each star we followed \citep{Turrini2023a} and used the individual elemental abundances listed in Table~\ref{table:abundance_all} to compute the dust-to-gas ratios in the three main compositional regions of the disc defined by \cite{turrini2023}.
 The first is the refractory-dominated region inwards of the water snowline (120\,K$<$T$<$1200\,K). The second is the volatile-dominated region where water and organics are in ice form (30\,K$<$T$<$120\,K). Finally the third is the outer region dominated by ultra-volatile molecules (T$<$30\,K). 

For each of these 18 combinations of initial conditions (3 stellar masses $\times$ 2 disc masses $\times$ 3 stellar metallicities and compositions) we simulated 10$^5$ forming planets. To quantify the impact on the planet-forming environment of these different combinations we introduced two global parameters: the gas reservoir and the solids reservoir metrics. The gas reservoir metric is defined as $log_{10}(M_{d}/0.05)$+$log_{10}(M_{*}/M_{\odot})$ and represents the relative abundance of gas (in dex) in the protoplanetary disc with respect to the solar nebula \citep{2021ApJturrini, Turrini2023b}. This parameter traces the abundances of H and He and controls the gas accretion efficiency of the giant planet. The solid reservoir metric includes the contribution of the stellar composition to link the relative gas abundance into the relative dust abundance with respect to the solar nebula, and is defined as $log_{10}(M_{d}/0.05)$+$log_{10}(M_{*}/M_{\odot})+[Z/H]$, where $Z$ is a proxy for the total abundance of heavy elements in the star computed from the most abundant elements C, N, O, Mg, Si, and Fe \citep{Lodders2010,Turrini2023a}. This parameter controls the core formation efficiency.

For each of the 18 sets of stellar boundary conditions we sampled different pebble sizes from millimetre to centimetre, while producing its associated planetary population, considering, however, a single size per synthetic planet formed (i.e. assuming monodisperse pebbles;  \citealt{Lyra2023}). We also varied the disc viscosity, $\alpha$, between 3$\times 10^{-4}$ and 3$\times 10^{-3}$ following recent observational results \citep{rosotti2023}. We set the characteristic radius, R$_C$, at 50\,au \citep{Andrews2010} and we used the \citet{Ida2016} prescription to analytically calculate the temperature of the disc to include the effects of viscous and irradiation heating. The range of planetary masses of the giant planets produced in the simulations extends from the lower mass bound of gas giants (M$_{P}$ > 30\,M$_{\oplus}$) well into the brown dwarfs regime (M$_{P}$ > 13\,M$_{J}$). However, it is worth pointing out that in the framework of the pebble accretion model, the  formation rate of brown dwarfs is set by core accretion alone and therefore severely underestimates the true number of brown dwarfs that can be formed, as most of them are likely to form by the disc instability process. In the following, we focus the discussion on the properties of the global populations of giant planets and do not distinguish between transiting and non-transiting planets to avoid biases introduced by the different migration regimes acting in the different mass ranges \citep{johansen2019,tanaka2020}.

\begin{figure}[t]
    \centering
    \includegraphics[width=\linewidth]{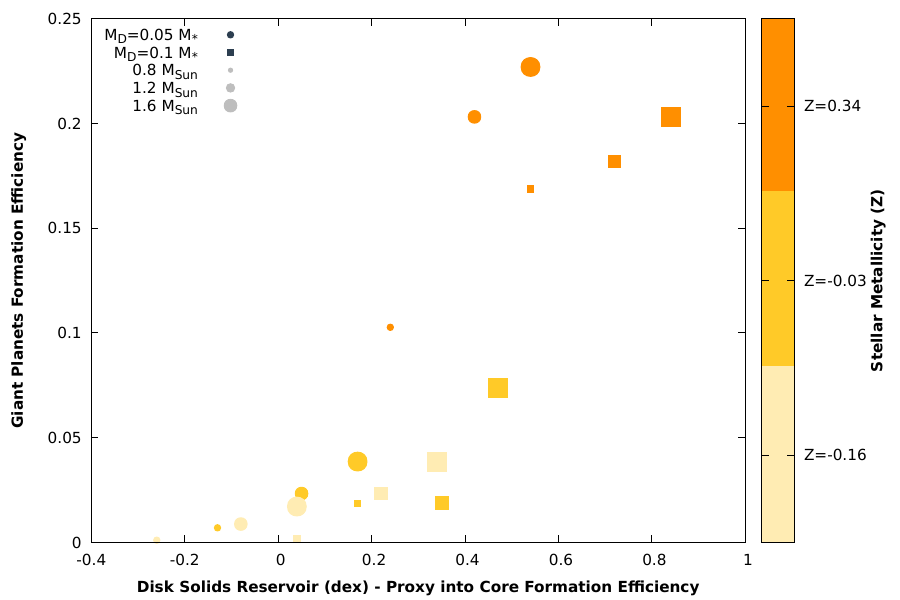}
    \caption{Correlation between the formation efficiency of giant planets, here defined as the fraction of giant planets that formed from the initial $5\times10^4$ seeds, and the solids reservoir of their planet-forming environments. The symbols are colour-coded according to the stellar metallicity Z.}
    \label{fig:sg_supply}
\end{figure}

\begin{figure}[b]
    \centering
    \includegraphics[width=\linewidth]{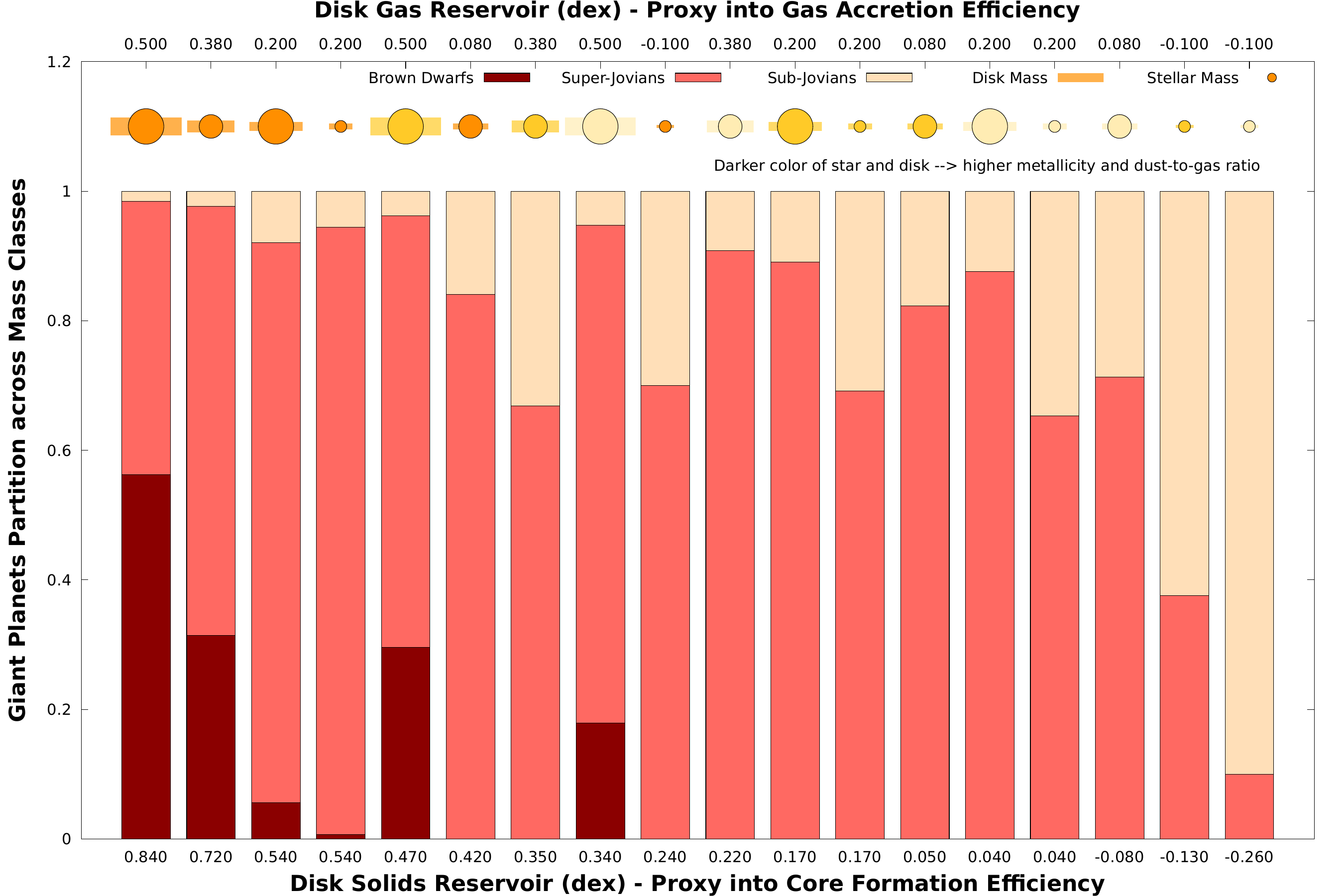}
    \caption{Partition of the synthetic populations of giant planets between sub-Jovians, super-Jovians, and brown dwarfs (see the main text for the definitions) depending on the host star characteristics. The size of the circles above every histogram bar represents $M_\star$, while cases with low or high disc masses are indicated using smaller (LDM) or larger (HDM) bars across the stars. The lower x-axis reports the values of the solid reservoir obtained from the specific stellar metallicity, and on the upper x-axis, we report the gas reservoir. }
    \label{fig:populations}
\end{figure}

\begin{figure*}[t]
    \centering
    \includegraphics[width=19cm]{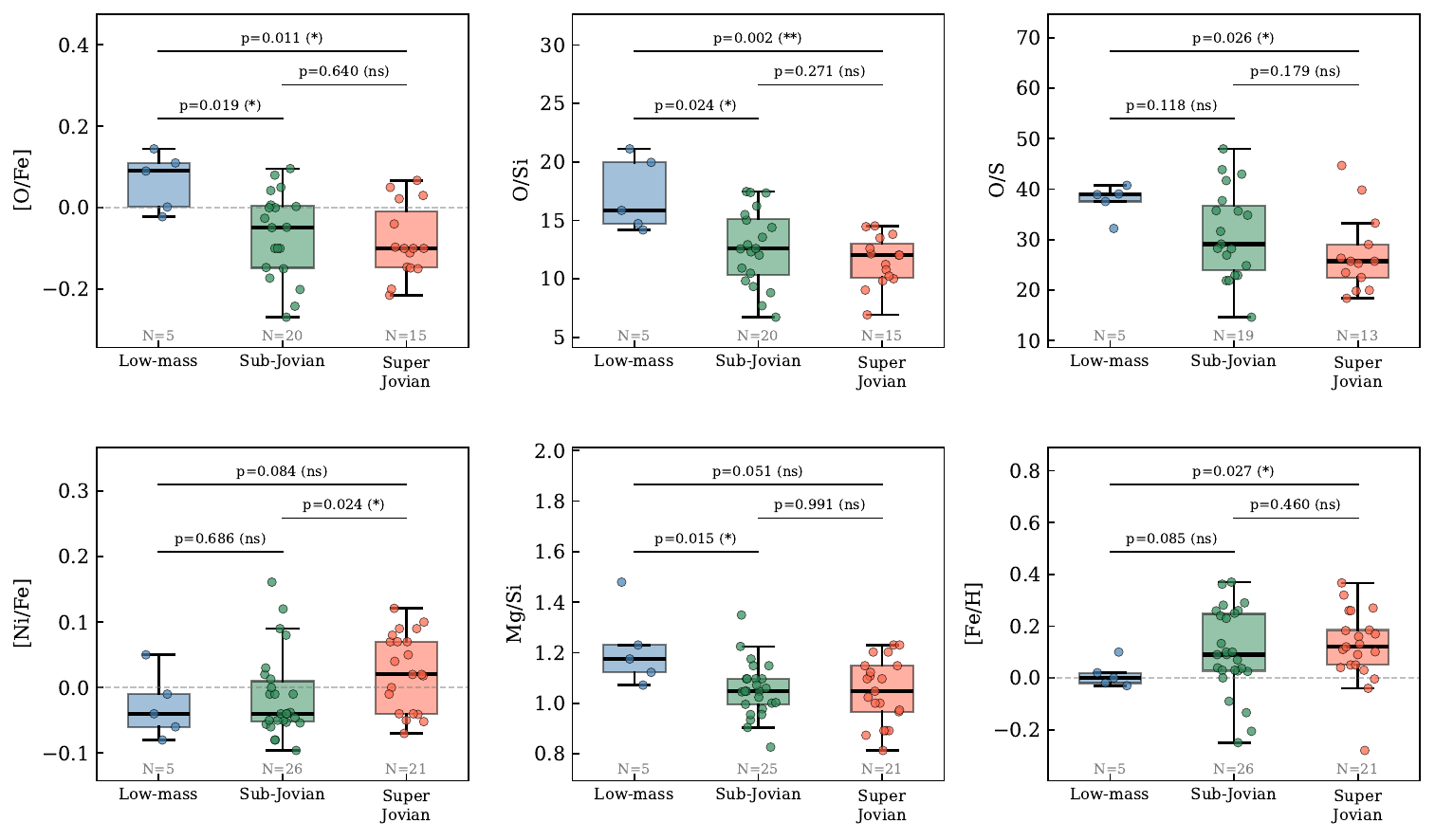}
    \caption{Box plots showing the distributions of the various abundance ratios (on the [X/Y] and X/Y scales) for the three main classes of exoplanets of the GAPS sample: low-mass (M$_P<30 \mathrm{M}_{\oplus}$ in blue), sub-Jovian ($30 \mathrm{M}_{\oplus}<\mathrm{M}_P<\mathrm{1.0\mathrm{M}_J}$ in green) and super-Jovian (M$_P>1 \mathrm{M}_J$ in red) planets. Above each pair of box plots, we report the $p$value from the Mann-Whitney test to verify whether the difference in abundances between the various classes is significant: ns stands for 'not significant', and the asterisk stands for significant.}
    \label{fig:classes}
\end{figure*}

In Fig. \ref{fig:sg_supply} we plot the formation efficiency of gas giants of all 18 sets of stellar boundary conditions as a function of the solids reservoir of their planet-forming environments. Here we define as giant planet formation efficiency the fraction of planets above 30 M$_{\oplus}$ formed from the $5\times10^4$ initial planetary seeds, independently on their final orbit. The size of the symbols traces the three stellar masses adopted for the host stars, the shape of the symbols the disc mass while the colour scale traces the stellar metallicity Z. The figure  illustrates the global proportionality between the giant planet formation efficiency and the solids reservoir, as the latter controls the growth of the core and, consequently, how frequently the forming planets reach the conditions to efficiently accrete gas from the disc. Figure \ref{fig:sg_supply} also reveals secondary proportionalities between the giant planet formation efficiency and each of the three stellar properties here considered, when the other two are kept fixed. Their global impact when considered together, however, is much larger than that of each of them individually, highlighting the importance of the planet-forming environment created by the host star for the outcomes of planet formation.

Figure \ref{fig:populations} further drives the importance of the planet-forming environment by illustrating how the giant planet populations partition between sub-Jovian planets (30 M$_{\oplus} < M_{P} < 1 M_{J}$, in cream pink), super-Jovian planets (1 M$_{J}$ < M$_{P}$ < 13 M$_{J}$, in salmon), and brown dwarfs (M${_P}$ > 13 M$_{J}$, in maroon) as a function of the different combinations of stellar and disc properties considered. Each column corresponds to one of the 18 initial combinations of the simulations, sorted in order of decreasing solid reservoir parameter, hence abundance of solids. As discussed above, the global characteristics of the formed planetary populations are shaped by the solids reservoir. Decreasing abundances of solids result in the formation of less and less massive planets, as the synthetic planetary populations go from being dominated by brown dwarfs and super-Jovian planets to being composed almost exclusively by sub-Jovian giants.
Second-order effects are evident in this figure as well, however. Populations 1 to 4 show a decreasing trend in the relative abundance of brown dwarfs for decreasing solid reservoirs, but populations 5 and 8, while characterised by lower solid reservoirs, contain larger fractions of brown dwarfs. These populations are characterised by the maximum value of the gas reservoir among our synthetic sample, illustrating how the relative formation efficiency of more massive planetary bodies is boosted in gas-rich discs.

Finally, the comparison of Figs. \ref{fig:sg_supply} and \ref{fig:populations} reveals the impact of the different stellar masses on the cumulative and relative abundances of the three classes of giant planets in planet-forming environments characterised by the same solids and gas reservoirs. By comparing populations 3 and 4, populations 11 and 12, and populations 14 and 15 we can see that larger stellar masses result in higher giant planet formation efficiencies (Fig. \ref{fig:sg_supply}) and in larger abundances of the most massive planetary bodies that can form. Specifically, population 3 shows larger abundances of brown dwarfs than population 4, while population 11 and 14 show larger abundances of super-Jovian planets with respect to population 12 and 15, respectively. This trend is motivated by the different orbital frequencies associated with planets, which in turn are the scaling factor determining the magnitude of their growth and migration rates. 

Following the partition of the simulations (low-mass M$_P<30\mathrm{M}_{\oplus}$; sub-Jovians 30 M$_{\oplus} < M_{P} < 1 M_{J}$, and super-Jovians 1 M$_{J}$ < M$_{P}$ < 13 M$_{J}$; no brown dwarfs in our sample, with M$_P$ the total planetary mass of the system), we performed Mann-Whitney tests to investigate whether the stellar abundances differ significantly between the hosts of low-mass planets, sub-Jovians, and super-Jovians, comparing the three classes pairwise. In particular, we considered [O/Fe], O/Si, O/S, [Ni/Fe], Mg/Si, and [Fe/H]. The box plots for the abundance ratios for the three different classes of planets are presented in Fig.\ref{fig:classes}. We report the $p$ values of each pairing (low-mass and sub-Jovian, sub-Jovian and super-Jovian, and low-mass and super-Jovian) in each panel: 'ns' stands for non-significant, and the asterisk stands for significant with threshold 0.05. There is clearly no difference in the chemical composition of sub-Jovian and super-Jovian hosts that is statistically meaningful, with the exception of [Ni/Fe]: the two distributions in the rest of the cases overlap. The more significant differences are obtained between low-mass planet hosts and sub-Jovian hosts, with the exception of [Ni/Fe] and O/S. This class-based analysis is consistent with the trends in Fig.\,\ref{fig:Ofe_co_mgsi_mp}. and it is subject to the same caveats: the low-mass planet hosts are also more metal-poor than the super-Jovian hosts (median [Fe/H] of 0.00 and +0.12\,dex, respectively; $p = 0.027$), and four of the five low-mass planet hosts belong to the \cite{2024filomeno} subsample. Moreover, the different classes also depend on the stellar mass, the mass of the protoplanetary disc, and the solids reservoir (as demonstrated by the simulations). It is also worth noting the lack of low-mass planet hosts (only five) compared to the other two classes: to draw more solid conclusions, we need a larger sample of chemically characterised stars with diverse planetary systems.

\section{Conclusions}\label{conclusion}

The detailed stellar chemical composition can reveal important information on the planet composition and formation. However, an accurate and precise stellar characterisation is pivotal in order to place further constraints on planet models. This characterisation should also be as homogeneous as possible among different studies (and within the same collaboration) to allow for a more extended study of a statistically significant sample. 
The GAPS collaboration pays great attention to these aspects of spectroscopic characterisation of planet hosts and adopts methods that are specifically tailored to deriving the atmospheric parameters of different types of stars (e.g. young stars, \citealt{2020baratella_gaps, 2024filomeno}, and old stars, \citealt{2022biazzo}) and the abundances of specific elements (e.g. C from atomic lines via equivalent widths or from the CH molecular band via spectral synthesis). 

We added 17 new targets that were observed within the BRIDGES GAPS sub-programme for planet atmosphere detection and characterisation purposes. We performed a detailed abundance analysis deriving atmospheric parameters and abundances of key elements, specifically, C, N, O, Mg, Si, S, Ti, Fe, and Ni. These stars were then added to the samples of \cite{2022biazzo} and \cite{2024filomeno} in the final GAPS sample, which consists of 55 stars. Our results are listed below.

\begin{itemize}
    \item  The C/O ratios of our stars, all below 0.8, indicate that the solids in their protoplanetary discs are expected to be silicate dominated. If rocky planets were to form, their mantles would mostly be dominated by olivine and pyroxene (Mg/Si $>1$ in 63\% of the stars), and those around the 37\% of stars with Fe/Mg $>0.9$ would have larger iron-core mass fractions than the Earth. The large star-to-star spread in all these ratios compared to the Sun shows that each planet host has its own peculiar chemical composition.
    \item More massive planets (Fig.\,\ref{fig:Ofe_co_mgsi_mp}) orbit stars with lower [O/Fe], O/Si, and O/S and higher C/O, while [C/Fe] and [O/H] show no trend with M$_P$: the O-based ratios seem to decrease because the other elements increase with M$_P$, not because O is depleted. Since M$_P$ also correlates with [Fe/H], we removed the metallicity dependence: the [O/Fe] trend then appears to be no longer significant, and the trends of C/O, O/Si, and O/S are only marginal. 
    \item  From the normalised C/O, N/O, and C/N ratios, we found qualitative indications of whether planets might have accreted their envelopes beyond the snowlines (e.g. HAT-P-11\,b and HAT-P-12\,b, for which stellar N was assumed) or closer to the star (e.g. HAT-P-26\,b and WASP-39\,b), while systems with measured stellar C, N, and O are consistent with stellar ratios. However, the large uncertainties on the planetary and stellar abundances, particularly for N, prevented us from drawing firmer conclusions.
    \item The population synthesis simulations, performed using the individual elemental abundances of three representative stars of our sample,
    showed that, through the solids reservoir of the disc, the stellar composition affects the efficiency of giant planet formation and the type of giant planets formed. Discs that are richer in solids build larger cores, which in turn can accrete more gas, resulting in more super-Jovians and brown dwarfs, whereas solid-poorer discs mainly form sub-Jovian giants. The solids reservoir also depends on the stellar and disc masses adopted in the simulations, and the combined effect of these properties is stronger than that of each of them individually: gas-rich discs favour the formation of brown dwarfs, and for the same solids and gas reservoirs, more massive stars produce more massive bodies.
    \item When dividing our sample by planet class (low-mass planets, sub-Jovians, and super-Jovians, with no brown dwarfs in our current sample), we found differences in [O/Fe], O/Si, and Mg/Si between low-mass planet and sub-Jovian hosts, while the distributions of the abundances of sub-Jovian and super-Jovian hosts overlap, without significant differences except for [Ni/Fe]. However, the low-mass planet hosts are also more metal poor and mostly belong to the \cite{2024filomeno} subsample, and the size of the sample (only five hosts) is still not sufficient to draw more solid conclusions. 
\end{itemize}

Taken together, these results show that metallicity emerges as one of the dominant factors in the observed abundance trends with planetary mass, which weaken when the [Fe/H] dependence is removed. In the planet populations predicted by the GroMiT population synthesis code, the stellar composition acts together with the stellar and disc masses in setting the planet-forming environment. At the same time, the large star-to-star spread in the abundance ratios shows that each host star provides different initial conditions for planet formation and that solar-scaled compositions are not an adequate approximation when modelling individual systems. The measured abundances of three representative stars as boundary conditions already produced different populations of giant planets in metal-rich and metal-poor discs, illustrating the value of chemically informed formation models.

The main limitations of our analysis are the size of the sample, in particular for individual planet classes, the lack of direct N (and in some cases, O) measurements in the host stars, and the precision and heterogeneity of the available planetary retrievals. An extension of the homogeneous chemical characterisation to all GAPS targets will allow us to control for metallicity and other dependences when testing the abundance--planet mass trends and to compare planet classes with statistically meaningful subsamples. Combined with homogeneous atmospheric retrievals from JWST, and in the near future, Ariel, such samples will turn the qualitative star--planet comparisons presented here into quantitative constraints on where and how giant planets accrete their envelopes. We will also apply the population synthesis to the full sample, moving from individual representative stars to the observed distribution of stellar compositions.

\begin{acknowledgements}
We thank the anonymous referee for their useful and constructive comments, which help improve greatly the manuscript.
This work made use of the Ariel Stellar Catalogue developed by the Stellar Characterisation WG in preparation of the ESA Ariel space mission. 
We acknowledge the Italian center for Astronomical Archives (IA2, \url{https://www.ia2.inaf.it}), part of the Italian National Institute for Astrophysics (INAF), for providing technical assistance, services, and supporting activities of the GAPS collaboration. 
The authors acknowledge financial contribution from the INAF GO Large Grants 2023 GAPS-2 and 2024 BRIDGES as well as from the European Union - Next Generation EU RRF M4C2 1.1 PRIN MUR 2022 project 2022CERJ49 (ESPLORA).
This work has been supported by Grant INAF AF2025 (CUP: C53C25002100005) “EXOplanet Formation, Evolution and Habitability (EXO-PATHS)." 
\end{acknowledgements}

\bibliographystyle{aa} 
\bibliography{bibliography}

\begin{appendix}
\nolinenumbers
\section{Complete line list}

We present the complete line list for each element we analysed. The details of the line selection and references are found in \cite{2022biazzo}. 

\begin{table*}[h]
\centering
\scriptsize
\caption{Atomic line list.}
\label{tab:linelist}
\begin{tabular}{lccc|lccc|lccc|lccc}
\hline\hline
Element & $\lambda$ (\AA) & $\chi$ (eV) & $\log gf$ & Element & $\lambda$ (\AA) & $\chi$ (eV) & $\log gf$ & Element & $\lambda$ (\AA) & $\chi$ (eV) & $\log gf$ & Element & $\lambda$ (\AA) & $\chi$ (eV) & $\log gf$ \\
\hline
C~{\sc i} & 5052.170 & 7.680 & -1.304 & Ti~{\sc ii} & 5154.070 & 1.570 & -1.750 & Fe~{\sc i} & 6136.995 & 2.198 & -2.950 & Fe~{\sc ii} & 6432.680 & 2.891 & -3.685 \\
C~{\sc i} & 5380.340 & 7.680 & -1.615 & Ti~{\sc ii} & 5336.790 & 1.580 & -1.590 & Fe~{\sc i} & 6157.728 & 4.076 & -1.260 & Fe~{\sc ii} & 6456.383 & 3.903 & -2.100 \\
C~{\sc i} & 6587.610 & 8.540 & -1.021 & Ti~{\sc ii} & 5381.020 & 1.570 & -1.920 & Fe~{\sc i} & 6187.990 & 3.943 & -1.720 & Fe~{\sc ii} & 6516.080 & 2.891 & -3.370 \\
N~{\sc i} & 7442.290 & 10.330 & -0.385 & Ti~{\sc ii} & 6491.560 & 2.061 & -1.793 & Fe~{\sc i} & 6200.313 & 2.608 & -2.450 & Ni~{\sc i} & 4806.984 & 3.679 & -0.640 \\
N~{\sc i} & 7468.310 & 10.336 & -0.190 & Ti~{\sc ii} & 6606.949 & 2.061 & -2.790 & Fe~{\sc i} & 6315.811 & 4.076 & -1.710 & Ni~{\sc i} & 4852.547 & 3.542 & -1.070 \\
N~{\sc i} & 8216.340 & 10.336 & +0.132 & Ti~{\sc ii} & 6680.133 & 3.095 & -1.855 & Fe~{\sc i} & 6322.685 & 2.588 & -2.446 & Ni~{\sc i} & 4904.407 & 3.542 & -0.170 \\
O~{\sc i} & 6300.304 & 0.000 & -9.717 & Fe~{\sc i} & 4835.868 & 4.103 & -1.500 & Fe~{\sc i} & 6330.850 & 4.733 & -1.158 & Ni~{\sc i} & 4913.968 & 3.743 & -0.630 \\
O~{\sc i} & 7771.940 & 9.150 & +0.324 & Fe~{\sc i} & 4875.878 & 3.332 & -2.020 & Fe~{\sc i} & 6336.824 & 3.686 & -0.856 & Ni~{\sc i} & 4946.029 & 3.796 & -1.290 \\
O~{\sc i} & 7774.160 & 9.150 & +0.174 & Fe~{\sc i} & 4907.732 & 3.430 & -1.840 & Fe~{\sc i} & 6344.149 & 2.433 & -2.923 & Ni~{\sc i} & 5003.734 & 1.676 & -3.130 \\
O~{\sc i} & 7775.390 & 9.150 & -0.046 & Fe~{\sc i} & 4999.113 & 4.186 & -1.740 & Fe~{\sc i} & 6469.193 & 4.835 & -0.770 & Ni~{\sc i} & 5010.934 & 3.635 & -0.870 \\
Mg~{\sc i} & 4730.030 & 4.350 & -2.347 & Fe~{\sc i} & 5036.922 & 3.017 & -3.068 & Fe~{\sc i} & 6495.742 & 4.835 & -0.940 & Ni~{\sc i} & 5032.723 & 3.898 & -1.270 \\
Mg~{\sc i} & 5528.405 & 4.346 & -0.620 & Fe~{\sc i} & 5044.211 & 2.851 & -2.059 & Fe~{\sc i} & 6498.939 & 0.958 & -4.699 & Ni~{\sc i} & 5082.339 & 3.658 & -0.630 \\
Mg~{\sc i} & 5711.088 & 4.346 & -1.724 & Fe~{\sc i} & 5067.150 & 4.220 & -0.930 & Fe~{\sc i} & 6574.228 & 0.990 & -5.023 & Ni~{\sc i} & 5155.125 & 3.898 & -0.650 \\
Mg~{\sc i} & 6318.717 & 5.108 & -1.970 & Fe~{\sc i} & 5141.739 & 2.424 & -2.190 & Fe~{\sc i} & 6609.110 & 2.559 & -2.692 & Ni~{\sc i} & 5435.855 & 1.986 & -2.590 \\
Mg~{\sc i} & 6319.240 & 5.110 & -2.220 & Fe~{\sc i} & 5162.273 & 4.178 & +0.020 & Fe~{\sc i} & 6627.545 & 4.548 & -1.500 & Ni~{\sc i} & 5462.485 & 3.847 & -0.930 \\
Si~{\sc i} & 5690.430 & 4.930 & -1.769 & Fe~{\sc i} & 5217.389 & 3.211 & -1.070 & Fe~{\sc i} & 6703.567 & 2.758 & -3.100 & Ni~{\sc i} & 5589.357 & 3.898 & -1.140 \\
Si~{\sc i} & 5701.104 & 4.930 & -2.050 & Fe~{\sc i} & 5228.377 & 4.220 & -1.290 & Fe~{\sc i} & 6713.745 & 4.790 & -1.410 & Ni~{\sc i} & 5593.733 & 3.898 & -0.840 \\
Si~{\sc i} & 5948.541 & 5.082 & -1.230 & Fe~{\sc i} & 5285.129 & 4.434 & -1.640 & Fe~{\sc i} & 6725.364 & 4.100 & -2.210 & Ni~{\sc i} & 5625.312 & 4.089 & -0.700 \\
Si~{\sc i} & 6091.919 & 5.871 & -1.400 & Fe~{\sc i} & 5293.959 & 4.143 & -1.870 & Fe~{\sc i} & 6726.673 & 4.610 & -1.050 & Ni~{\sc i} & 5641.881 & 4.105 & -1.080 \\
Si~{\sc i} & 6125.021 & 5.614 & -1.570 & Fe~{\sc i} & 5373.709 & 4.473 & -0.860 & Fe~{\sc i} & 6733.150 & 4.640 & -1.580 & Ni~{\sc i} & 5682.198 & 4.105 & -0.499 \\
Si~{\sc i} & 6142.483 & 5.619 & -1.480 & Fe~{\sc i} & 5386.334 & 4.154 & -1.770 & Fe~{\sc i} & 6745.965 & 4.070 & -2.710 & Ni~{\sc i} & 5748.350 & 1.680 & -3.260 \\
Si~{\sc i} & 6145.016 & 5.616 & -1.440 & Fe~{\sc i} & 5389.479 & 4.415 & -0.570 & Fe~{\sc i} & 6750.164 & 2.420 & -2.655 & Ni~{\sc i} & 5760.830 & 4.110 & -0.800 \\
Si~{\sc i} & 6243.810 & 5.620 & -1.242 & Fe~{\sc i} & 5397.618 & 3.634 & -2.480 & Fe~{\sc i} & 6753.465 & 4.560 & -2.350 & Ni~{\sc i} & 5805.210 & 4.170 & -0.640 \\
Si~{\sc i} & 6414.980 & 5.871 & -1.100 & Fe~{\sc i} & 5398.279 & 4.445 & -0.720 & Fe~{\sc i} & 6786.860 & 4.190 & -1.900 & Ni~{\sc i} & 5996.730 & 4.236 & -1.060 \\
Si~{\sc i} & 6518.733 & 5.954 & -1.500 & Fe~{\sc i} & 5472.709 & 4.209 & -1.495 & Fe~{\sc i} & 6806.856 & 2.730 & -3.140 & Ni~{\sc i} & 6053.685 & 4.236 & -1.070 \\
Si~{\sc i} & 6555.463 & 5.984 & -1.000 & Fe~{\sc i} & 5522.447 & 4.209 & -1.550 & Fe~{\sc i} & 6810.267 & 4.610 & -1.000 & Ni~{\sc i} & 6086.288 & 4.266 & -0.510 \\
Si~{\sc i} & 6848.580 & 5.860 & -1.524 & Fe~{\sc i} & 5539.280 & 3.642 & -2.660 & Fe~{\sc i} & 6820.374 & 4.640 & -1.160 & Ni~{\sc i} & 6108.110 & 1.680 & -2.450 \\
S~{\sc i} & 4694.113 & 6.525 & -1.673 & Fe~{\sc i} & 5543.150 & 3.695 & -1.570 & Fe~{\sc i} & 6839.835 & 2.560 & -3.450 & Ni~{\sc i} & 6111.066 & 4.088 & -0.830 \\
S~{\sc i} & 4695.443 & 6.525 & -1.829 & Fe~{\sc i} & 5543.936 & 4.217 & -1.140 & Fe~{\sc i} & 6843.655 & 4.550 & -0.860 & Ni~{\sc i} & 6128.960 & 1.680 & -3.330 \\
S~{\sc i} & 6757.171 & 7.869 & -0.350 & Fe~{\sc i} & 5546.992 & 4.217 & -1.910 & Fe~{\sc i} & 6855.723 & 4.610 & -1.710 & Ni~{\sc i} & 6130.130 & 4.270 & -0.960 \\
Ti~{\sc i} & 4805.415 & 2.345 & +0.150 & Fe~{\sc i} & 5576.089 & 3.430 & -0.894 & Fe~{\sc i} & 6857.251 & 4.070 & -2.150 & Ni~{\sc i} & 6133.960 & 4.090 & -1.830 \\
Ti~{\sc i} & 4820.411 & 1.502 & -0.441 & Fe~{\sc i} & 5584.765 & 3.573 & -2.320 & Fe~{\sc i} & 6858.155 & 4.610 & -0.950 & Ni~{\sc i} & 6175.360 & 4.089 & -0.559 \\
Ti~{\sc i} & 4885.079 & 1.887 & +0.358 & Fe~{\sc i} & 5636.696 & 3.640 & -2.610 & Fe~{\sc i} & 6862.496 & 4.560 & -1.430 & Ni~{\sc i} & 6176.810 & 4.090 & -0.260 \\
Ti~{\sc i} & 4913.614 & 1.873 & +0.160 & Fe~{\sc i} & 5638.262 & 4.220 & -0.870 & Fe~{\sc i} & 6864.314 & 4.560 & -2.290 & Ni~{\sc i} & 6177.240 & 1.830 & -3.500 \\
Ti~{\sc i} & 5016.161 & 0.848 & -0.574 & Fe~{\sc i} & 5641.434 & 4.256 & -1.063 & Fe~{\sc i} & 6880.630 & 4.150 & -2.250 & Ni~{\sc i} & 6186.709 & 4.105 & -0.960 \\
Ti~{\sc i} & 5022.870 & 0.830 & -0.434 & Fe~{\sc i} & 5662.516 & 4.178 & -0.573 & Fe~{\sc i} & 6898.290 & 4.220 & -2.230 & Ni~{\sc i} & 6191.171 & 1.676 & -2.353 \\
Ti~{\sc i} & 5024.840 & 0.820 & -0.602 & Fe~{\sc i} & 5691.497 & 4.301 & -1.520 & Fe~{\sc ii} & 4508.290 & 2.856 & -2.350 & Ni~{\sc i} & 6204.604 & 4.088 & -1.140 \\
Ti~{\sc i} & 5039.960 & 0.020 & -1.130 & Fe~{\sc i} & 5701.545 & 2.559 & -2.216 & Fe~{\sc ii} & 4576.340 & 2.844 & -2.980 & Ni~{\sc i} & 6223.981 & 4.105 & -0.970 \\
Ti~{\sc i} & 5064.650 & 0.050 & -0.991 & Fe~{\sc i} & 5856.088 & 4.294 & -1.570 & Fe~{\sc ii} & 4582.830 & 2.844 & -3.220 & Ni~{\sc i} & 6230.090 & 4.110 & -1.260 \\
Ti~{\sc i} & 5210.390 & 0.050 & -0.884 & Fe~{\sc i} & 5859.578 & 4.549 & -0.620 & Fe~{\sc ii} & 4620.520 & 2.828 & -3.310 & Ni~{\sc i} & 6327.604 & 1.676 & -3.150 \\
Ti~{\sc i} & 5219.702 & 0.021 & -2.292 & Fe~{\sc i} & 5862.353 & 4.549 & -0.365 & Fe~{\sc ii} & 4629.340 & 2.807 & -2.480 & Ni~{\sc i} & 6370.340 & 3.540 & -1.940 \\
Ti~{\sc i} & 5739.470 & 2.250 & -0.600 & Fe~{\sc i} & 5916.247 & 2.453 & -2.994 & Fe~{\sc ii} & 4635.320 & 5.956 & -1.580 & Ni~{\sc i} & 6378.247 & 4.154 & -0.830 \\
Ti~{\sc i} & 5866.451 & 1.067 & -0.840 & Fe~{\sc i} & 5930.180 & 4.652 & -0.251 & Fe~{\sc ii} & 4670.180 & 2.583 & -4.070 & Ni~{\sc i} & 6384.668 & 4.154 & -1.130 \\
Ti~{\sc i} & 5953.160 & 1.887 & -0.329 & Fe~{\sc i} & 5934.655 & 3.928 & -1.170 & Fe~{\sc ii} & 4993.350 & 2.807 & -3.684 & Ni~{\sc i} & 6586.308 & 1.951 & -2.810 \\
Ti~{\sc i} & 5965.828 & 1.879 & -0.409 & Fe~{\sc i} & 5956.694 & 0.859 & -4.605 & Fe~{\sc ii} & 5264.812 & 3.230 & -3.120 & Ni~{\sc i} & 6598.611 & 4.236 & -0.980 \\
Ti~{\sc i} & 6091.170 & 2.270 & -0.423 & Fe~{\sc i} & 5976.775 & 3.943 & -1.290 & Fe~{\sc ii} & 5325.553 & 3.221 & -3.222 & Ni~{\sc i} & 6635.137 & 4.419 & -0.830 \\
Ti~{\sc i} & 6098.660 & 3.060 & -0.010 & Fe~{\sc i} & 5984.814 & 4.733 & -0.280 & Fe~{\sc ii} & 5414.073 & 3.221 & -3.750 & Ni~{\sc i} & 6767.784 & 1.830 & -2.060 \\
Ti~{\sc i} & 6126.224 & 1.067 & -1.424 & Fe~{\sc i} & 5987.066 & 4.795 & -0.556 & Fe~{\sc ii} & 5425.257 & 3.199 & -3.372 & Ni~{\sc i} & 6772.321 & 3.660 & -0.960 \\
Ti~{\sc i} & 6258.102 & 1.443 & -0.431 & Fe~{\sc i} & 6003.012 & 3.881 & -1.120 & Fe~{\sc ii} & 5991.376 & 3.153 & -3.560 & Ni~{\sc i} & 6842.043 & 3.660 & -1.440 \\
Ti~{\sc i} & 6261.098 & 1.430 & -0.479 & Fe~{\sc i} & 6024.058 & 4.548 & -0.052 & Fe~{\sc ii} & 6084.111 & 3.199 & -3.780 &  &  &  &  \\
Ti~{\sc i} & 6743.127 & 0.900 & -1.630 & Fe~{\sc i} & 6056.005 & 4.733 & -0.460 & Fe~{\sc ii} & 6149.258 & 3.889 & -2.800 &  &  &  &  \\
Ti~{\sc ii} & 4779.980 & 2.050 & -1.260 & Fe~{\sc i} & 6078.491 & 4.795 & -0.370 & Fe~{\sc ii} & 6247.557 & 3.892 & -2.329 &  &  &  &  \\
\hline
\end{tabular}
\end{table*}

\section{Comparison with input values, the Ariel sample, and the solar neighbourhood} \label{comparison}

In this appendix we present the comparison plots of the spectroscopically derived atmospheric parameters with the input values derived in Sect.\,\ref{input} and with the Ariel sample, and the comparison plots of our abundances and literature values. The main results are summarised in Sect.\,\ref{input}.
\par

\subsection{Stellar parameters: Input values and [Fe/H]} \label{ariel parameters}

\begin{figure*}
    \sidecaption
    \includegraphics[width=12cm]{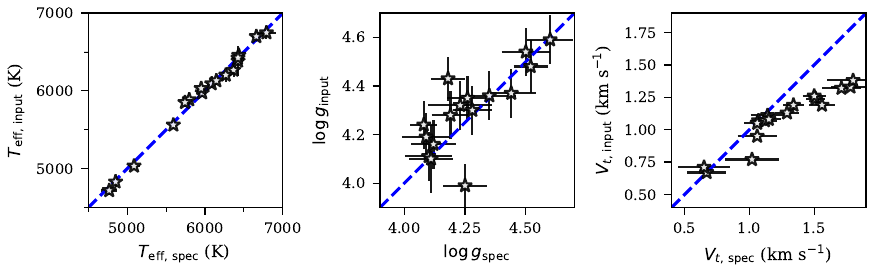}
    \caption{Comparison between input (y-axis) and spectroscopically derived (x-axis) parameters. The blue dashed line represents the 1:1 relation. The details of the computation of the y-axis variables are described in Sect. \ref{q2}.}
    \label{fig:input_spec}
\end{figure*}

\begin{figure*}[!tp]
    \begin{minipage}[t]{\columnwidth}
        \centering
        \includegraphics[width=8.8cm]{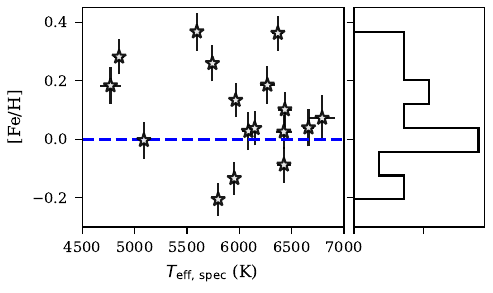}
        \caption{Comparison of [Fe/H] vs. \teff (left panel) and the histogram of [Fe/H] (right panel). There is no correlation between the metallicity and temperatures (Spearman $p-$value is 0.45), meaning that there are no systematics in our analysis.}
        \label{fig:feh_teff}
    \end{minipage}\hfill
    \begin{minipage}[t]{\columnwidth}
        \centering
        \includegraphics[width=8.8cm]{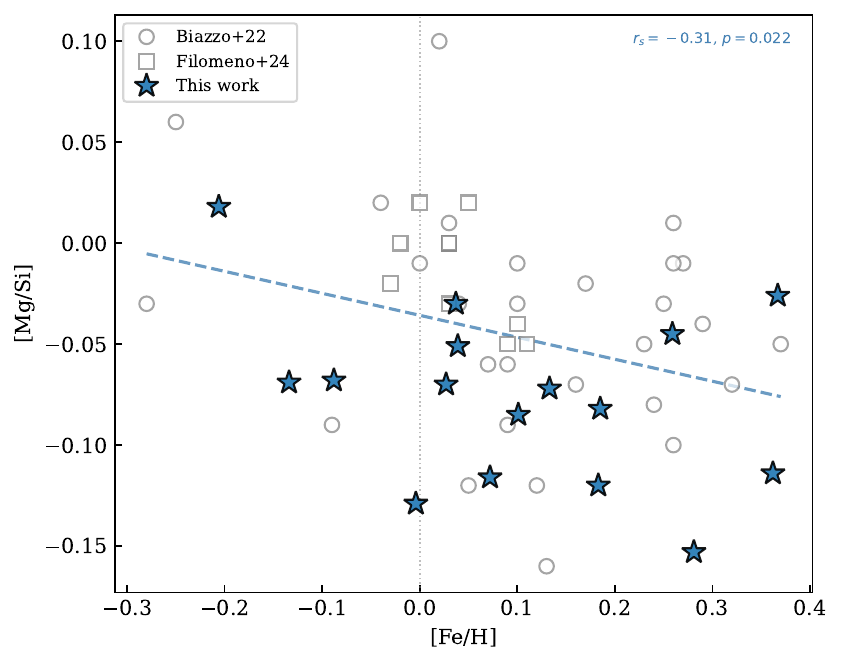}
        \caption{[Mg/Si] as a function of [Fe/H] for the complete sample.}
        \label{fig:mgsi_feh}
    \end{minipage}
\end{figure*}

In Fig.\,\ref{fig:input_spec}, we compare our spectroscopically derived stellar parameters (x-axis) with the initial values (y-axis) described in Sect.~\ref{q2}. The agreement is excellent, indicating good accuracy in our spectroscopic measurements. For WASP-35 and WASP-76, we derived a spectroscopic \logg\, with differences of -0.25\,dex and +0.26\,dex with respect to the input value, respectively. Regarding the first target, we found that the \textit{Gaia} RVS analysis reported a value of 4.25\,dex, in perfect agreement with our spectroscopic estimate. Instead, for the latter target, our estimates of the stellar parameters well agree with the results in \cite{2022A&A...663A.161M} and \cite{2024perdelwitz} (this latter in particular reported a \logg=4.32$\pm$0.06 dex). Finally, our spectroscopic V$_t$ diverge greatly for stars with \teff$\gtrsim$6400\,K, which represents the temperature limit of the adopted relation. Similarly, the \cite{2012Adibekyan} relation is valid up to 6500\,K: in general, if we extrapolate expected values for the hottest stars in our sample, we would reach 2.0-2.2 \kms, similar to the spectroscopic estimates. We recall that micro-turbulence velocity is an ad-hoc parameter introduced in 1D analysis to account for small-scale convection in the photosphere; therefore, we considered our spectroscopic determinations as the true values.
We also present the distribution of [Fe/H] as a function of \teff for the new 17 targets we analysed in Fig.\,\ref{fig:feh_teff}.
\par

\subsection{Comparison with the Ariel sample} \label{ariel comparison}

\begin{figure*}
    \centering
    \includegraphics[width=17cm]{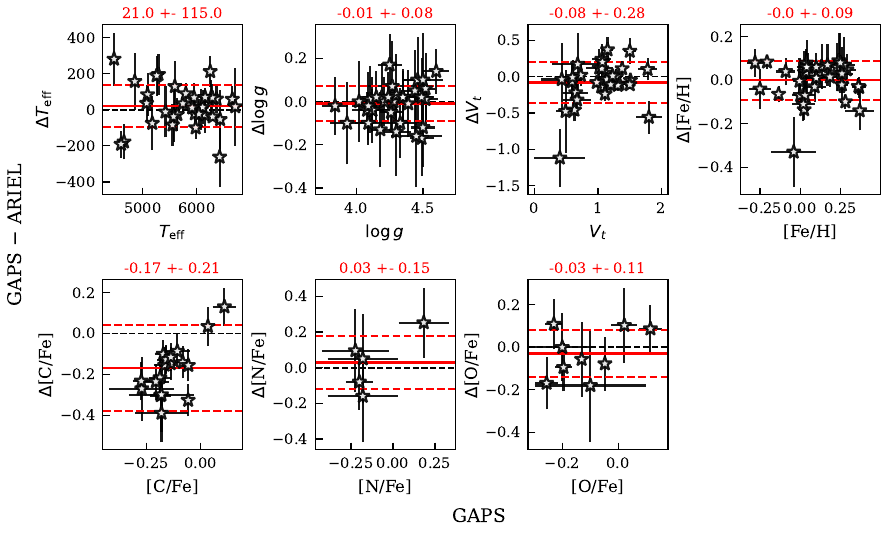}
    \caption{Discrepancies between the GAPS and Ariel samples for the stars in common, as a function of the values derived in GAPS: atmospheric parameters (top row, 34 stars) and abundance ratios [C/Fe], [N/Fe], and [O/Fe] (bottom row). The text in red reports the mean value with the respective rms, indicated as the red continuous and dashed lines, respectively.}
    \label{fig:ariel_param}
\end{figure*}

In Fig.\,\ref{fig:ariel_param} (top row), we compare temperatures, gravities, micro-turbulence velocities, and [Fe/H] with the Ariel sample. Our sample has 34 out of 55 stars in common with Ariel, with 14 from this work and 20 from \cite{2022biazzo}. None of the stars in \citet{2024filomeno} are included in the Ariel sample. The outliers can be explained by different line lists or by different criteria adopted for the EW measurements.
The stars that have the largest differences in terms of \teff, \logg, $V_t$, and [Fe/H] with the Ariel sample can be divided into two \teff regimes: cool stars (\teff$<5500$\,K) and hot stars (\teff$>5500$\,K).
The cool stars that deviate the most are WASP-43, HAT-P-20, and HAT-P-12. In general, we found that the GAPS values tend to agree better with \textit{Gaia} in \teff (e.g. WASP-43 has a difference of only 49\,K, while Ariel-\textit{Gaia} is -232 K). However, we found also systematically smaller \logg in GAPS and Ariel than \textit{Gaia}. In general, atmospheric parameters variations compensate in this type of analysis, so that the metallicities in the end are comparable within uncertainties. Moreover, another limitation of the EW method in this temperature regime is the continuum determination due to line crowding. This affects mostly the measurements of the ionised lines, so their number decreases, affecting the derivation of \logg. However, we want to point out that the ionisation equilibrium is satisfied in all cases for Fe and for Ti in the GAPS samples, especially for these outlier stars, making our values more reliable.
The hottest outliers are HAT-P-67, and KELT-6. In both cases, the GAPS \teff agrees better with \textit{Gaia} than the Ariel sample: KELT-6 in particular has only +46\,K of difference between GAPS and \textit{Gaia}. HAT-P-67 is a fast rotator, so in addition to the temperature, the rotational velocity also hampers the measurements of the EWs. All these stars have \teff$>6200$\,K, where the EW might again be limited in some cases, possibly also by rising NLTE effects.
Overall, we cannot definitely determine whether one sample is better than the other because they both use similar approaches that in these temperature regimes (cool and hot) can create problems.

The comparison between the abundance ratios [C/Fe], [N/Fe], and [O/Fe] is shown in the bottom row of Fig.\,\ref{fig:ariel_param}. We note remarkable agreement for N and O, and a slight offset in the C abundances, with our sample, on average, more C-poor than the Ariel sample. This can be the result of the different diagnostics employed, specifically, the \ion{C}{I} lines and CH molecular band used for the GAPS sample and the three different diagnostics (C$_2$, CN, and EW of atomic lines for \teff$>5000$\,K) in Ariel, as discussed in \cite{2024da_silva}.
\par

\subsection{Comparison with the solar neighbourhood} \label{ariel abundances}

\begin{figure*}
    \sidecaption
    \includegraphics[width=12cm]{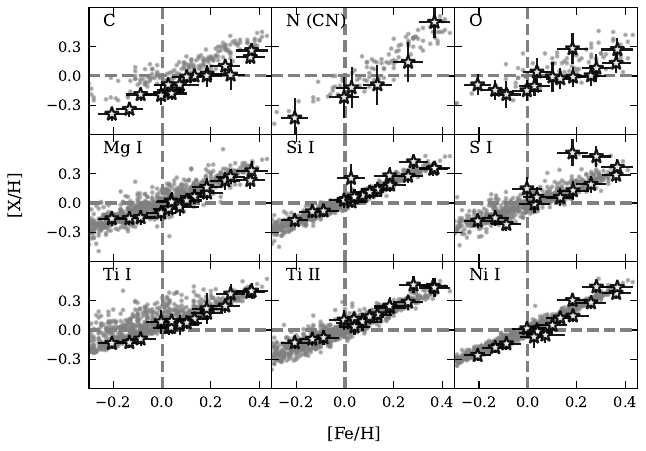}
    \caption{[X/H] as a function of [Fe/H], where the dashed lines represent the solar values. The grey dots display the published abundances of the comparison samples, each referred to the Sun as analysed in the original works: the Ariel stellar catalogue (\citealt{2024da_silva}) for C, N, and O; \cite{2020costasilva} for S; \cite{2012Adibekyan} for Mg, Si, neutral and ionised Ti, and Ni. Our abundances are referred to the solar scale of \cite{2022biazzo}.}
    \label{fig:xh_feh}
\end{figure*}

\begin{figure*}
    \sidecaption
    \includegraphics[width=12cm]{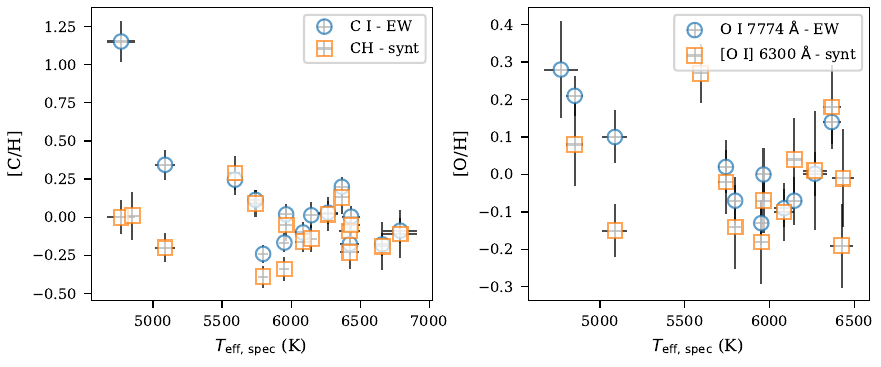}
    \caption{Abundances of C (left panel) and O (right panel) as a function of \teff. The blue circles stand for the values obtained with the EW, while the orange squares represent abundances derived with the synthesis method.}
    \label{fig:co_teff}
\end{figure*}

In Fig. \ref{fig:xh_feh} we show the distribution of [X/H] as a function of [Fe/H] of our sample (star-like symbols) overplotted against published abundances of stars in the solar neighbourhood (grey dots). For our sample, we plot the C and O abundances reported in Table~\ref{table:abundances_all}, derived from the diagnostics shown in Fig.\,\ref{fig:co_teff}. For the comparison samples, we show the published values of the Ariel stellar catalogue \citep{2024da_silva} for C, N, and O, and of the HARPS-GTO planet search sample of \cite{2020costasilva} and \cite{2012Adibekyan} for S and all the other elements, respectively. These abundances are differential with respect to the Sun as analysed in each original work, while ours are referred to the solar scale of \cite{2022biazzo}; we therefore did not renormalise them to a common solar scale. Compared with a linear fit to each comparison sample at the same [Fe/H], the median offsets of our stars are within 0.07\,dex for Mg, Si, S, Ti, and Ni. For O, the median offset from the trend of the comparison sample is $-0.12$\,dex ($-0.07$\,dex in the mean), driven by a few stars, while the stars in common with the Ariel sample agree within $-0.03$\,dex (Appendix~\ref{ariel comparison}). The larger offset for C ($-0.17$\,dex) agrees with that found for the stars in common with the Ariel sample (Appendix~\ref{ariel comparison}), and is mainly due to the different diagnostics. For N, the offset ($-0.12$\,dex, based on six stars) is of the order of the difference between the solar N abundances adopted in the two works.
\par

\begin{table*}
\centering
\caption{Elemental abundance ratios on the X/Y scale for the complete GAPS sample presented here.}
\label{tab:XY_ratios}
\resizebox{\textwidth}{!}{
\begin{tabular}{lccccccccccl}
\toprule
ID & C/O & N/O & C/N & S/N & Fe/Mg & Mg/Si & C/Si & C/S & O/Si & O/S & Source \\
\hline
\midrule
HAT-P-1 & $0.59\pm0.06$ & $0.16\pm0.20$ & $3.63\pm0.20$ & $0.21\pm0.23$ & $0.93\pm0.06$ & $1.00\pm0.06$ & $5.78\pm0.05$ & $17.14\pm0.13$ & $9.82\pm0.05$ & $29.11\pm0.13$ & This work \\
HAT-P-11 & $0.30\pm0.16$ & $\cdots$ & $\cdots$ & $\cdots$ & $0.84\pm0.08$ & $0.89\pm0.10$ & $4.07\pm0.12$ & $5.85\pm0.18$ & $13.80\pm0.14$ & $19.82\pm0.19$ & This work \\
HAT-P-33 & $\cdots$ & $\cdots$ & $\cdots$ & $\cdots$ & $0.85\pm0.09$ & $1.04\pm0.10$ & $4.55\pm0.07$ & $\cdots$ & $\cdots$ & $\cdots$ & This work \\
HAT-P-47 & $\cdots$ & $\cdots$ & $\cdots$ & $\cdots$ & $1.03\pm0.10$ & $0.90\pm0.09$ & $5.43\pm0.07$ & $\cdots$ & $\cdots$ & $\cdots$ & This work \\
HAT-P-67 & $\cdots$ & $\cdots$ & $\cdots$ & $\cdots$ & $\cdots$ & $\cdots$ & $3.53\pm0.14$ & $\cdots$ & $\cdots$ & $\cdots$ & This work \\
HD\,80606 & $0.52\pm0.08$ & $0.35\pm0.16$ & $1.51\pm0.16$ & $0.10\pm0.19$ & $0.86\pm0.09$ & $1.11\pm0.08$ & $6.37\pm0.06$ & $15.24\pm0.13$ & $12.13\pm0.06$ & $29.04\pm0.13$ & This work \\
HD\,189733 & $0.47\pm0.09$ & $0.15\pm0.21$ & $3.02\pm0.22$ & $0.35\pm0.25$ & $0.99\pm0.07$ & $0.87\pm0.07$ & $4.59\pm0.09$ & $8.59\pm0.17$ & $9.82\pm0.07$ & $18.37\pm0.16$ & This work \\
HD\,209458 & $0.48\pm0.05$ & $0.18\pm0.20$ & $2.63\pm0.21$ & $0.19\pm0.23$ & $0.97\pm0.06$ & $1.00\pm0.05$ & $5.22\pm0.06$ & $13.52\pm0.12$ & $10.91\pm0.03$ & $28.25\pm0.11$ & This work \\
HD\,332231 & $0.35\pm0.12$ & $\cdots$ & $\cdots$ & $\cdots$ & $0.82\pm0.05$ & $1.10\pm0.05$ & $4.99\pm0.07$ & $12.08\pm0.16$ & $14.39\pm0.10$ & $34.83\pm0.17$ & This work \\
KELT-3 & $0.54\pm0.13$ & $\cdots$ & $\cdots$ & $\cdots$ & $0.95\pm0.05$ & $0.97\pm0.05$ & $6.03\pm0.05$ & $\cdots$ & $11.22\pm0.12$ & $\cdots$ & This work \\
KELT-4 & $0.54\pm0.11$ & $\cdots$ & $\cdots$ & $\cdots$ & $0.91\pm0.06$ & $1.00\pm0.06$ & $6.18\pm0.06$ & $20.84\pm0.06$ & $11.51\pm0.10$ & $38.82\pm0.10$ & This work \\
KELT-8 & $0.69\pm0.06$ & $0.26\pm0.20$ & $2.69\pm0.20$ & $0.17\pm0.23$ & $0.85\pm0.08$ & $1.06\pm0.08$ & $5.32\pm0.05$ & $15.85\pm0.12$ & $7.69\pm0.05$ & $22.91\pm0.12$ & This work \\
WASP-12 & $0.60\pm0.06$ & $\cdots$ & $\cdots$ & $\cdots$ & $0.96\pm0.06$ & $0.97\pm0.06$ & $5.45\pm0.06$ & $15.24\pm0.15$ & $9.04\pm0.05$ & $25.29\pm0.14$ & This work \\
WASP-127 & $0.28\pm0.06$ & $0.09\pm0.20$ & $3.16\pm0.21$ & $0.27\pm0.21$ & $0.72\pm0.05$ & $1.22\pm0.05$ & $4.78\pm0.06$ & $11.83\pm0.09$ & $17.34\pm0.05$ & $42.95\pm0.08$ & This work \\
WASP-35 & $0.35\pm0.07$ & $\cdots$ & $\cdots$ & $\cdots$ & $0.84\pm0.04$ & $1.00\pm0.05$ & $4.36\pm0.07$ & $12.39\pm0.12$ & $12.56\pm0.05$ & $35.73\pm0.10$ & This work \\
WASP-69 & $0.45\pm0.18$ & $\cdots$ & $\cdots$ & $\cdots$ & $0.81\pm0.05$ & $0.83\pm0.06$ & $3.00\pm0.16$ & $6.53\pm0.20$ & $6.71\pm0.11$ & $14.62\pm0.16$ & This work \\
WASP-76 & $0.63\pm0.05$ & $\cdots$ & $\cdots$ & $\cdots$ & $1.07\pm0.07$ & $0.90\pm0.07$ & $5.56\pm0.05$ & $15.67\pm0.10$ & $8.81\pm0.05$ & $24.83\pm0.09$ & This work \\
TOI-1136 & $0.37\pm0.06$ & $\cdots$ & $\cdots$ & $\cdots$ & $0.79\pm0.09$ & $1.17\pm0.07$ & $5.62\pm0.07$ & $14.13\pm0.09$ & $15.01\pm0.06$ & $37.71\pm0.08$ & \cite{2024filomeno} \\
TOI-1430 & $0.37\pm0.23$ & $0.06\pm0.11$ & $5.89\pm0.25$ & $0.43\pm0.13$ & $0.81\pm0.12$ & $1.17\pm0.09$ & $7.76\pm0.24$ & $13.80\pm0.25$ & $21.11\pm0.07$ & $37.54\pm0.10$ & \cite{2024filomeno} \\
TOI-1726 & $0.37\pm0.07$ & $\cdots$ & $\cdots$ & $\cdots$ & $0.83\pm0.12$ & $1.10\pm0.11$ & $4.79\pm0.10$ & $17.78\pm0.11$ & $12.91\pm0.07$ & $47.96\pm0.08$ & \cite{2024filomeno} \\
TOI-179 & $0.36\pm0.27$ & $0.12\pm0.17$ & $3.09\pm0.29$ & $0.27\pm0.17$ & $0.79\pm0.12$ & $1.23\pm0.11$ & $5.25\pm0.26$ & $11.48\pm0.27$ & $14.72\pm0.12$ & $32.20\pm0.13$ & \cite{2024filomeno} \\
TOI-2048 & $\cdots$ & $\cdots$ & $4.79\pm0.43$ & $0.41\pm0.18$ & $0.87\pm0.13$ & $1.17\pm0.11$ & $7.41\pm0.41$ & $11.75\pm0.41$ & $\cdots$ & $\cdots$ & \cite{2024filomeno} \\
TOI-2076 & $0.32\pm0.24$ & $0.10\pm0.10$ & $3.39\pm0.26$ & $0.26\pm0.19$ & $0.87\pm0.13$ & $1.12\pm0.12$ & $6.46\pm0.25$ & $13.18\pm0.29$ & $19.95\pm0.06$ & $40.74\pm0.16$ & \cite{2024filomeno} \\
TOI-4515 & $0.63\pm0.10$ & $0.17\pm0.10$ & $3.63\pm0.13$ & $0.26\pm0.12$ & $0.78\pm0.12$ & $1.23\pm0.10$ & $6.76\pm0.10$ & $14.13\pm0.12$ & $10.76\pm0.06$ & $22.49\pm0.09$ & \cite{2024filomeno} \\
TOI-5082 & $0.35\pm0.08$ & $\cdots$ & $\cdots$ & $\cdots$ & $0.83\pm0.08$ & $1.07\pm0.09$ & $5.01\pm0.09$ & $13.80\pm0.09$ & $14.18\pm0.11$ & $39.04\pm0.10$ & \cite{2024filomeno} \\
TOI-5398 & $0.35\pm0.04$ & $\cdots$ & $\cdots$ & $\cdots$ & $0.95\pm0.11$ & $1.05\pm0.11$ & $6.03\pm0.09$ & $15.14\pm0.21$ & $17.46\pm0.09$ & $43.85\pm0.21$ & \cite{2024filomeno} \\
TOI-5543 & $0.60\pm0.28$ & $0.11\pm0.24$ & $5.50\pm0.21$ & $0.35\pm0.13$ & $0.83\pm0.15$ & $1.05\pm0.15$ & $7.59\pm0.21$ & $15.85\pm0.20$ & $12.59\pm0.25$ & $26.30\pm0.23$ & \cite{2024filomeno} \\
HAT-P-12 & $0.31\pm0.18$ & $\cdots$ & $\cdots$ & $\cdots$ & $0.68\pm0.09$ & $1.35\pm0.08$ & $5.01\pm0.13$ & $\cdots$ & $16.22\pm0.14$ & $\cdots$ & \cite{2022biazzo} \\
HAT-P-14 & $\cdots$ & $\cdots$ & $\cdots$ & $\cdots$ & $1.12\pm0.10$ & $0.89\pm0.10$ & $5.15\pm0.06$ & $17.05\pm0.06$ & $\cdots$ & $\cdots$ & \cite{2022biazzo} \\
HAT-P-15 & $0.54\pm0.15$ & $\cdots$ & $\cdots$ & $\cdots$ & $0.78\pm0.11$ & $1.15\pm0.11$ & $5.37\pm0.06$ & $13.80\pm0.15$ & $10.00\pm0.16$ & $25.70\pm0.21$ & \cite{2022biazzo} \\
HAT-P-17 & $0.36\pm0.05$ & $0.11\pm0.22$ & $3.19\pm0.21$ & $0.26\pm0.24$ & $0.72\pm0.08$ & $1.20\pm0.09$ & $5.29\pm0.07$ & $12.12\pm0.11$ & $14.52\pm0.08$ & $33.26\pm0.12$ & \cite{2022biazzo} \\
HAT-P-18 & $\cdots$ & $\cdots$ & $\cdots$ & $\cdots$ & $0.91\pm0.11$ & $0.95\pm0.11$ & $6.03\pm0.15$ & $12.30\pm0.14$ & $\cdots$ & $\cdots$ & \cite{2022biazzo} \\
HAT-P-20 & $0.44\pm0.25$ & $\cdots$ & $\cdots$ & $\cdots$ & $0.95\pm0.11$ & $1.12\pm0.11$ & $5.89\pm0.17$ & $\cdots$ & $13.49\pm0.22$ & $\cdots$ & \cite{2022biazzo} \\
HAT-P-21 & $\cdots$ & $\cdots$ & $\cdots$ & $\cdots$ & $0.74\pm0.08$ & $1.10\pm0.07$ & $7.53\pm0.05$ & $16.11\pm0.13$ & $\cdots$ & $\cdots$ & \cite{2022biazzo} \\
HAT-P-22 & $0.68\pm0.15$ & $0.19\pm0.26$ & $3.56\pm0.21$ & $0.26\pm0.21$ & $0.58\pm0.13$ & $1.20\pm0.13$ & $4.70\pm0.07$ & $13.55\pm0.05$ & $6.92\pm0.16$ & $19.95\pm0.15$ & \cite{2022biazzo} \\
HAT-P-26 & $0.55\pm0.08$ & $\cdots$ & $\cdots$ & $\cdots$ & $0.55\pm0.10$ & $1.48\pm0.09$ & $8.71\pm0.08$ & $21.39\pm0.07$ & $15.85\pm0.08$ & $38.90\pm0.08$ & \cite{2022biazzo} \\
HAT-P-29 & $0.46\pm0.15$ & $\cdots$ & $\cdots$ & $\cdots$ & $1.02\pm0.11$ & $0.98\pm0.11$ & $5.76\pm0.07$ & $12.90\pm0.16$ & $12.59\pm0.17$ & $28.18\pm0.22$ & \cite{2022biazzo} \\
HAT-P-3 & $0.54\pm0.10$ & $0.24\pm0.12$ & $2.24\pm0.07$ & $0.19\pm0.16$ & $0.76\pm0.12$ & $1.10\pm0.11$ & $5.62\pm0.05$ & $11.75\pm0.14$ & $10.47\pm0.11$ & $21.88\pm0.17$ & \cite{2022biazzo} \\
HAT-P-30 & $0.54\pm0.05$ & $0.16\pm0.09$ & $3.33\pm0.08$ & $0.27\pm0.16$ & $0.98\pm0.09$ & $1.10\pm0.09$ & $6.49\pm0.05$ & $12.37\pm0.14$ & $12.02\pm0.07$ & $22.91\pm0.15$ & \cite{2022biazzo} \\
HAT-P-36 & $0.47\pm0.13$ & $\cdots$ & $\cdots$ & $\cdots$ & $0.83\pm0.11$ & $1.15\pm0.12$ & $5.60\pm0.09$ & $20.80\pm0.13$ & $12.02\pm0.14$ & $44.67\pm0.18$ & \cite{2022biazzo} \\
HAT-P-4 & $0.41\pm0.20$ & $\cdots$ & $\cdots$ & $\cdots$ & $0.91\pm0.09$ & $1.07\pm0.09$ & $6.30\pm0.06$ & $12.86\pm0.16$ & $15.49\pm0.21$ & $31.62\pm0.26$ & \cite{2022biazzo} \\
KELT-6 & $0.41\pm0.20$ & $\cdots$ & $\cdots$ & $\cdots$ & $0.74\pm0.05$ & $1.10\pm0.06$ & $5.93\pm0.06$ & $16.33\pm0.10$ & $14.45\pm0.21$ & $39.81\pm0.22$ & \cite{2022biazzo} \\
Qatar-1 & $0.44\pm0.20$ & $\cdots$ & $\cdots$ & $\cdots$ & $0.81\pm0.09$ & $1.00\pm0.10$ & $4.47\pm0.16$ & $11.22\pm0.15$ & $10.23\pm0.17$ & $25.70\pm0.17$ & \cite{2022biazzo} \\
Qatar-2 & $\cdots$ & $\cdots$ & $\cdots$ & $\cdots$ & $0.93\pm0.13$ & $0.89\pm0.09$ & $\cdots$ & $\cdots$ & $\cdots$ & $\cdots$ & \cite{2022biazzo} \\
TRES-4 & $\cdots$ & $\cdots$ & $\cdots$ & $\cdots$ & $1.07\pm0.08$ & $0.93\pm0.08$ & $6.56\pm0.08$ & $19.81\pm0.04$ & $\cdots$ & $\cdots$ & \cite{2022biazzo} \\
WASP-10 & $\cdots$ & $\cdots$ & $2.29\pm0.23$ & $\cdots$ & $1.17\pm0.10$ & $0.81\pm0.11$ & $4.17\pm0.17$ & $\cdots$ & $\cdots$ & $\cdots$ & \cite{2022biazzo} \\
WASP-11 & $0.49\pm0.17$ & $\cdots$ & $\cdots$ & $\cdots$ & $0.72\pm0.10$ & $1.02\pm0.09$ & $4.57\pm0.13$ & $10.72\pm0.15$ & $9.33\pm0.13$ & $21.88\pm0.15$ & \cite{2022biazzo} \\
WASP-13 & $\cdots$ & $\cdots$ & $\cdots$ & $\cdots$ & $0.83\pm0.08$ & $1.15\pm0.09$ & $4.24\pm0.08$ & $10.16\pm0.08$ & $\cdots$ & $\cdots$ & \cite{2022biazzo} \\
WASP-38 & $\cdots$ & $\cdots$ & $\cdots$ & $\cdots$ & $1.02\pm0.08$ & $1.02\pm0.07$ & $7.22\pm0.06$ & $21.79\pm0.02$ & $\cdots$ & $\cdots$ & \cite{2022biazzo} \\
WASP-39 & $\cdots$ & $\cdots$ & $\cdots$ & $\cdots$ & $0.79\pm0.08$ & $1.15\pm0.10$ & $5.27\pm0.08$ & $9.81\pm0.05$ & $\cdots$ & $\cdots$ & \cite{2022biazzo} \\
WASP-43 & $\cdots$ & $\cdots$ & $\cdots$ & $\cdots$ & $0.87\pm0.16$ & $1.23\pm0.12$ & $\cdots$ & $\cdots$ & $\cdots$ & $\cdots$ & \cite{2022biazzo} \\
WASP-54 & $0.51\pm0.01$ & $\cdots$ & $\cdots$ & $\cdots$ & $1.00\pm0.08$ & $0.95\pm0.10$ & $6.98\pm0.09$ & $18.35\pm0.12$ & $13.55\pm0.09$ & $35.64\pm0.12$ & \cite{2022biazzo} \\
WASP-60 & $0.41\pm0.15$ & $\cdots$ & $\cdots$ & $\cdots$ & $0.87\pm0.09$ & $1.05\pm0.09$ & $7.08\pm0.06$ & $16.98\pm0.16$ & $17.38\pm0.16$ & $41.69\pm0.22$ & \cite{2022biazzo} \\
XO-2N & $0.57\pm0.15$ & $0.12\pm0.26$ & $4.72\pm0.21$ & $0.31\pm0.21$ & $0.74\pm0.13$ & $1.05\pm0.11$ & $6.99\pm0.06$ & $15.28\pm0.04$ & $12.30\pm0.16$ & $26.92\pm0.15$ & \cite{2022biazzo} \\
XO-2S & $0.56\pm0.15$ & $0.11\pm0.26$ & $4.95\pm0.21$ & $0.38\pm0.21$ & $0.71\pm0.13$ & $1.00\pm0.11$ & $6.68\pm0.06$ & $13.02\pm0.02$ & $12.02\pm0.16$ & $23.44\pm0.15$ & \cite{2022biazzo} \\
\bottomrule
\end{tabular}
}
\end{table*}

\end{appendix}

\end{document}